\documentclass[11pt,letterpaper]{article}

\usepackage[T1]{fontenc}
\usepackage{lmodern}
\usepackage[letterpaper,margin=1in]{geometry}
\usepackage{microtype}
\usepackage{setspace}
\usepackage{amsmath,amsfonts,amssymb,bm}
\usepackage{graphicx}
\usepackage{xcolor}
\usepackage{array}
\usepackage{booktabs}
\usepackage{rotating}              % wide ablation table is set on a rotated page
\newcolumntype{L}[1]{>{\raggedright\arraybackslash}p{#1}}
\graphicspath{{figures/}}

\usepackage[font=small,labelfont=bf,labelsep=period,justification=justified,singlelinecheck=false]{caption}

\usepackage[section]{placeins}   % keep floats inside the section that cites them

\usepackage{titlesec}
\titleformat{\section}{\large\bfseries}{\thesection}{0.75em}{}
\titleformat{\subsection}{\normalsize\bfseries}{\thesubsection}{0.75em}{}
\titleformat{\subsubsection}{\normalsize\bfseries\itshape}{\thesubsubsection}{0.75em}{}
\titleformat{\paragraph}[runin]{\normalsize\bfseries\itshape}{}{0pt}{}
\titlespacing*{\section}{0pt}{2.4ex plus .4ex minus .2ex}{1.2ex plus .2ex}
\titlespacing*{\subsection}{0pt}{2.0ex plus .4ex minus .2ex}{1.0ex plus .2ex}
\titlespacing*{\subsubsection}{0pt}{1.8ex plus .4ex minus .2ex}{0.8ex plus .2ex}
\titlespacing*{\paragraph}{0pt}{1.4ex plus .3ex minus .1ex}{0.6em}

\renewenvironment{abstract}{%
  \section*{Abstract}}{\par}

\usepackage[numbers,square,sort&compress]{natbib}
\usepackage[colorlinks=true,linkcolor=blue!50!black,citecolor=green!40!black,urlcolor=blue!50!black,breaklinks=true]{hyperref}

\newcommand{\degC}[1]{\ensuremath{#1\,^{\circ}\mathrm{C}}}
\newcommand{\aff}[1]{\textsuperscript{#1}}
\newcommand{\correspondingauthor}[1]{\thanks{\textit{Corresponding author}: #1}}

\makeatletter
\renewcommand\@fnsymbol[1]{\ifcase#1\or\textdagger\fi}
\renewcommand\@maketitle{%
  \def\@makefnmark{\textsuperscript{\normalfont\@thefnmark,}}
  \newpage\null\vskip 1em
  \begin{center}%
    {\LARGE\bfseries \@title \par}\vskip 1.5em
    {\large \lineskip .5em \@author \par}\vskip 1em
    {\small \@date \par}%
  \end{center}\par\vskip 1em}
\makeatother
\newcommand{\blfootnote}[1]{\begingroup\renewcommand\thefootnote{}\NoHyper\footnotetext{#1}\endNoHyper\endgroup}  % unmarked footnote
\title{Interpolated Crowdsourced Observations Improve Precipitation Phase
Classification in Mountain Regions}

\author{Emma Golub\correspondingauthor{Emma Golub,
emmaa.golub@gmail.com}\aff{1},
Meghan Collins\aff{2},
Nayoung Hur\aff{1},
Keith Jennings\aff{3},
and Sean O'Neil\aff{2,4}}

\date{
\aff{1}Lynker Corporation, Louisville, Colorado\\
\aff{2}Desert Research Institute, Reno, Nevada\\
\aff{3}University of Vermont, Burlington, Vermont\\
\aff{4}University of Nevada, Reno, Nevada}

\hypersetup{pdftitle={Interpolated Crowdsourced Observations Improve Precipitation Phase Classification in Mountain Regions},
  pdfauthor={Emma Golub, Meghan Collins, Nayoung Hur, Keith Jennings, Sean O'Neil}}

\begin{document}

\maketitle
\blfootnote{\textit{This work has been submitted to Artificial Intelligence for the Earth Systems (AIES), American Meteorological Society (AMS). Copyright in this work may be transferred without further notice.}}

%%%%%%%%%%%%%%%%%%%%%%%%%%%%%%%%%%%%%%%%%%%%%%%%%%%%%%%%%%%%%%%%%%%%%
% ABSTRACT (250 words maximum)
%%%%%%%%%%%%%%%%%%%%%%%%%%%%%%%%%%%%%%%%%%%%%%%%%%%%%%%%%%%%%%%%%%%%%
\begin{abstract}
Precipitation phase partitioning methods relying on sparse weather station networks and near-surface temperature thresholds struggle to classify rain and snow accurately near freezing (0 to \degC{4}). This shortcoming degrades weather and streamflow forecasts that are important for water resources management. In response, we created a framework that integrates crowdsourced reports of rain, snow, and mixed precipitation from Mountain Rain or Snow (MRoS) volunteers with weather station and reanalysis-derived meteorological datasets to classify precipitation phase. The framework interpolates input data to an hourly 1-km grid and deploys a calibrated XGBoost machine learning (ML) model trained on held-out MRoS labels across the Sierra Nevada Mountains (SNM) and Colorado Rocky Mountains (CRM) from October 2022 to May 2026. We benchmarked the output against eight standard partitioning methods and reported confidence intervals. The ML model correctly predicted 91.2\% of precipitation phase observations in SNM and 91.4\% in CRM, exceeding all benchmark methods in both domains. Near freezing, the model reached 85.6\% and 82.7\% accuracy in SNM and CRM, respectively, against 69.1\% and 74.3\% for each domain's best benchmark. Restricted to near-surface temperature inputs, the model produced results comparable to those of standard partitioning benchmarks, highlighting improvement from the addition of interpolated predictors. We additionally explored a selective rule that lets the model abstain where rain and snow are not confidently separable, flagging uncertain cases rather than forcing the model to choose. This work underscores the value of using crowdsourced and gridded meteorological data in phase prediction.
\end{abstract}

%%%%%%%%%%%%%%%%%%%%%%%%%%%%%%%%%%%%%%%%%%%%%%%%%%%%%%%%%%%%%%%%%%%%%
% SIGNIFICANCE STATEMENT (120 words maximum)
%%%%%%%%%%%%%%%%%%%%%%%%%%%%%%%%%%%%%%%%%%%%%%%%%%%%%%%%%%%%%%%%%%%%%
\section*{Significance Statement}
Predicting whether precipitation falls as rain or snow is essential for water-supply and flood forecasting. However, this is challenging and prone to errors at near-freezing temperatures, where sparse weather stations and simple temperature-based methods often misclassify precipitation phase. We show that combining crowdsourced phase reports from volunteer observers with station, reanalysis, and terrain data on a common grid improves rain--snow prediction across California and Colorado mountain ranges, especially near freezing. Our findings point toward expanding volunteer observing networks as valuable supplements to weather stations, and future work should test their effect on snowpack and streamflow forecasts.

%%%%%%%%%%%%%%%%%%%%%%%%%%%%%%%%%%%%%%%%%%%%%%%%%%%%%%%%%%%%%%%%%%%%%
% MAIN BODY OF PAPER
%%%%%%%%%%%%%%%%%%%%%%%%%%%%%%%%%%%%%%%%%%%%%%%%%%%%%%%%%%%%%%%%%%%%%
\section{Introduction}
\label{sec:intro}

Determining whether cold-season precipitation falls as rain or snow is a critical yet challenging area of research in mountain hydrology and water resource management. Mountain snowpacks function as natural storage, accumulating water through the winter and releasing it gradually during the melt season \citep{viviroli2007,immerzeel2020}, making them important contributors to downstream water supply. Seasonal snowpack supplies water to more than one-sixth of the global population \citep{barnett2005}, and in the western United States, 53\% of total runoff originates as snowmelt \citep{li2017snowrunoff}. Rainfall, in contrast, generates runoff that is difficult to capture, reducing water storage and contributing to potentially hazardous streamflow conditions. Errors in classifying precipitation phase can propagate into snowpack estimates and runoff timing \citep{jennings2019sensitivity} and into the operational water-supply and flood forecasts that depend on them \citep{harpold2017rain}. Moreover, snowfall as a fraction of western U.S. cold-season precipitation has declined over historical records \citep{knowles2006,mote2018}, intensifying flooding \citep{davenport2020} and threatening reliable water supply. Rain-on-snow flood risk is also projected to increase at higher elevations where seasonal snow persists \citep{musselman2018}, compounding uncertainty for water supply planning \citep{siirila2021}.

Precipitation phase remains difficult to classify accurately in mountainous regions for several reasons, especially at air temperatures near freezing. Mountain precipitation gauges are sparse relative to the heterogeneous conditions they are intended to record \citep{suri2024,bertoncini2025}. Few weather stations report precipitation phase itself, and those that do are typically concentrated at airports and lower elevations \citep{elmore2014mping}. Where mountain stations exist, cold-air pooling, wind exposure, inversions, and steep elevation gradients can also distort their measurements from actual conditions \citep{molotch2006,lundquist2008rain,rasmussen2012,wayand2016}. Near freezing, hydrometeors may fall as graupel, ice pellets, freezing rain, or a mix of solid and liquid phases, among others \citep{cortinas2004,harpold2017rain}, whose varying distributions can overlap at the same surface temperature. Consequently, across the Northern Hemisphere, all traditional phase partitioning methods exhibit degraded performance at air temperatures slightly above freezing \citep{jennings2018spatial}, highlighting challenges in separating rain from snow using surface temperature alone.

Various model architectures and predictor sets have been explored, but limits on predictive accuracy near freezing remain. Most land surface and hydrologic models partition rain from snow with a single near-surface air-temperature threshold, dual-threshold ranges, or sigmoidal curves fit to station observations \citep{dai2008,harpold2017rain,jennings2018spatial}. The selection of method matters and can alter simulated snow accumulation and melt \citep{jennings2019sensitivity}. Wet-bulb temperature has been shown to improve precipitation phase classification relative to air temperature methods by capturing the evaporative cooling effect of hydrometeors falling through unsaturated air \citep{harder2013,ding2014,sims2015,wang2019}. However, no combination of surface measurements completely resolves the energy exchanges along the path of the hydrometeor in the atmospheric column, so errors tend to concentrate near freezing \citep{feiccabrino2015,jennings2025}. Fine-tuning model architectures based on near-surface meteorology alone does not necessarily improve predictive skill either, as shown by \citet{jennings2025}.

These shortcomings in precipitation phase prediction suggest we revisit the variety and resolution of input data. Ground-based precipitation phase reports in mountainous regions can supplement unevenly distributed automated weather stations, and crowdsourcing has the potential to fill observations where instruments are absent \citep{muller2015}. The Mountain Rain or Snow (MRoS) project already explores this by collecting visual reports of rain, snow, and mixed precipitation from volunteers \citep{arienzo2021}. MRoS reports have helped characterize rain--snow and mixed conditions through their use in benchmarking phase partitioning methods \citep{jennings2025}, validating satellite precipitation products \citep{yu2024}, and even evaluating rain--snow line transitions during storms \citep{bingham2025}. The value of MRoS reports as a predictor compiled alongside station and satellite data has yet to be investigated.

We thus explored how to overcome limitations in phase prediction using machine learning and supplemented input datasets. Two research questions frame our work:
\begin{enumerate}
  \item To what extent does compiling and interpolating a wider variety
  of predictors (i.e., crowdsourced phase observations, station
  meteorology, and reanalysis-derived probability of liquid
  precipitation) improve rain--snow classification, especially near
  freezing?
  \item Does model uncertainty reflect where volunteer observers
  reported mixed precipitation?
\end{enumerate}

% ======================================================================
\section{Study domains and period}
\label{sec:domains}

Our study is centered in two mountainous domains: 1) a subset of the Sierra Nevada Mountains in California and Nevada (SNM) and 2) a subset of the Colorado Rocky Mountains (CRM). We selected these regions for their mountainous terrain and high density of MRoS observations and weather stations. The domains differ in snow fraction (64\% of reports in SNM against 82\% in CRM), in report density (15,337 rain--snow reports in SNM against 3,492 in CRM), and in snow climate. The Sierra Nevada Mountains have a median SNOw TElemetry (SNOTEL) station elevation of 2,439 m and peak snow water equivalent (SWE) near 30 March, while the Colorado Rockies are roughly 600 m higher (median 3,037 m) with peak SWE occurring a week later \citep{sturm1995,serreze1999}. Sierra Nevada cold-season precipitation is dominated by atmospheric rivers, which deliver warm storms with high and variable snow levels \citep{dettinger2011,guan2016,minder2013}, whereas the Colorado Rockies are colder and typically receive lower water-equivalent snowfall \citep{sturm1995,trujillo2014}.

\begin{figure}[!htbp]
  \centering
  \includegraphics[width=0.95\textwidth]{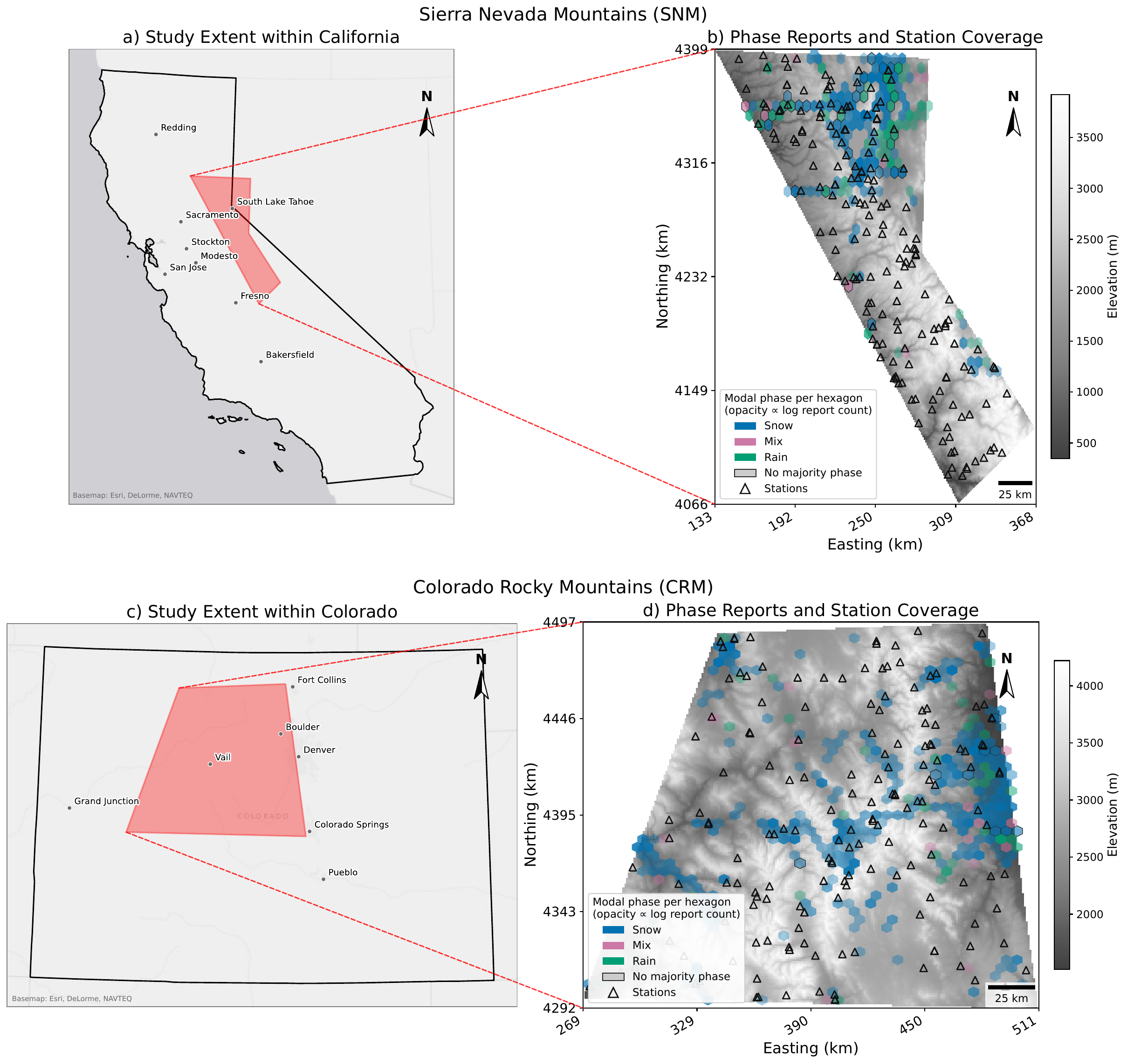}
  \caption{Study domains and observation coverage for SNM (a, b) and CRM (c, d). (a, c) Each domain (red polygon) within its state, with reference cities. (b, d) MRoS reports within each domain, over the 1-km DEM (grayscale; elevation color bar at right). Reports are binned into hexagons colored by the most frequently reported phase (blue, snow; pink, mixed; green, rain). Hexagon opacity scales with the log of the report count, and a dark outline marks hexagons where no phase holds a majority.}
  \label{fig:domain}
\end{figure}

We bounded each domain within its respective polygon (Fig.~\ref{fig:domain}) and selected the study period to span 1 October 2022 to 1 May 2026, removing summer months that do not typically exhibit near-freezing temperatures (section~\ref{sec:qc}).

% ======================================================================
\section{Data}
\label{sec:data}

\subsection{Crowdsourced phase observations}
\label{sec:data-mros}

Through the MRoS network, volunteer observers submit timestamped, geolocated reports of rain, snow, or mixed-phase precipitation \citep{arienzo2021}. Volunteers join the network by opting in to receive text alerts on incoming winter storms and they use a browser-based app to record their observations of precipitation phase (rain, snow, or mixed phase). Observers are asked to classify graupel as snow, freezing rain as rain, and to exclude hail and sleet, while the ``mixed'' label is reserved for ambiguous or rapidly transitioning precipitation.

Each submission is screened using the \texttt{rainOrSnowTools} package \citep{rainorsnowtools}, where quality control automatically flags reports that lack a valid phase label (rain, snow, or mixed), fall outside the contiguous U.S., or contain comment keywords indicating errors, tests, duplicates, or hail. It also flags reports with unrealistic meteorology: snow reported at $\ge$\degC{10}, rain at $\le-$\degC{5}, relative humidity $<$30\%, an average station distance $\ge$200 km or nearest station $\ge$30 km, fewer than five stations, or a non-significant ($p > 0.05$) temperature lapse-rate fit.

\subsection{Station meteorology}
\label{sec:data-station}

We collected surface meteorological observations at varying timescales from four public weather station networks (Table~\ref{tab:sources}) via the \texttt{rainOrSnowTools} R package \citep{rainorsnowtools}: the Hydrometeorological Automated Data System (HADS; \citealp{hads}), NOAA's National Centers for Environmental Information Local Climatological Data (LCD; \citealp{lcd}), the NRCS Water and Climate Center (WCC) networks \citep{nrcsawdb}, and NOAA's Meteorological Assimilation Data Ingest System (MADIS; \citealp{madis}). For each MRoS report, the package identifies stations within one degree of latitude and longitude of the report location and retrieves observations within one hour of the report time. Timestamps are converted to UTC and temperatures to $^{\circ}$C. MADIS requests are limited to observations passing that network's own quality-control checks, and MADIS records from providers already covered by the other networks are removed to avoid duplicates. We retain air temperature, dewpoint temperature, and relative humidity, from which we derive wet-bulb temperature (section~\ref{sec:qc}).

\subsection{Probability of liquid precipitation}
\label{sec:data-plp}

We obtained half-hourly, 0.1$^{\circ}$ probability of liquid precipitation (pLP) fields from the Integrated Multi-satellitE Retrievals for the Global Precipitation Measurement (IMERG GPM) \citep{huffman2023atbd} via OPeNDAP. pLP is a diagnostic estimate of precipitation phase computed as a logistic function of near-surface wet-bulb temperature using the lookup tables of \citet{sims2015}. We used the Final Run (GPM\_3IMERGHH.07; \citealp{huffman2023imergfinal}), which lags real time by roughly 3.5 months and draws its meteorological inputs from ERA5 reanalysis \citep{hersbach2020era5} until 30 September 2025. We used the Late Run (GPM\_3IMERGHHL.07; \citealp{huffman2023imerglate}), which draws them from the Japan Meteorological Agency (JMA) numerical weather prediction (NWP) fields, for later dates.

\subsection{Elevation}
\label{sec:data-terrain}

We clipped 10-m digital elevation models (DEMs) from USGS 3DEP \citep{usgs3dep} to each domain, reprojected to a regional coordinate system, and aggregated to 1 km by averaging the 10-m cells. The resulting 1-km DEM defines the analysis grid used in the interpolation procedure (section~\ref{sec:interp}) and is later used as a predictor variable.

\begin{table}[!htbp]
  \centering
  \caption{Input datasets.}
  \label{tab:sources}
  \footnotesize
  \setlength{\tabcolsep}{4pt}
  \renewcommand{\arraystretch}{1.15}
  \begin{tabular}{L{4.6cm}L{2.7cm}L{1.8cm}L{2.3cm}L{3.4cm}}
    \toprule
    Dataset & Type & Spatial resolution & Temporal resolution &
    Variables provided \\
    \midrule
    Hydrometeorological Automated Data System (HADS) &
    Automated weather station network & Point & 5--15 minutes &
    Air temperature \\[4pt]
    National Centers for Environmental Information's Local Climatological Data (LCD) &
    Automated weather station network & Point & Hourly &
    Air temperature, dewpoint temperature, relative humidity \\[4pt]
    NRCS Water and Climate Center (WCC) &
    Automated weather station network & Point & Hourly &
    Air temperature, dewpoint temperature, relative humidity \\[4pt]
    Meteorological Assimilation Data Ingest System (MADIS) &
    Weather station network database & Point &
    Varies by contributing network &
    Air temperature, dewpoint temperature, relative humidity \\[4pt]
    USGS 3DEP DEM & Elevation & 10 m & Static & Elevation \\[4pt]
    Integrated Multi-satellitE Retrievals for the Global Precipitation
    Measurement mission (IMERG GPM) & Reanalysis-derived &
    $0.1^{\circ}$ & Half-hourly &
    Probability of liquid precipitation (pLP), 0--100 \\[4pt]
    MRoS Network & Volunteer citizen scientist observations & Point &
    Sub-hourly (event-based, timestamped to the second) &
    Categorical precipitation phase: rain, snow, mixed \\
    \bottomrule
  \end{tabular}
\end{table}

% ======================================================================
\section{Methods}
\label{sec:methods}

\begin{figure}[!htbp]
  \centering
  \includegraphics[width=0.98\textwidth]{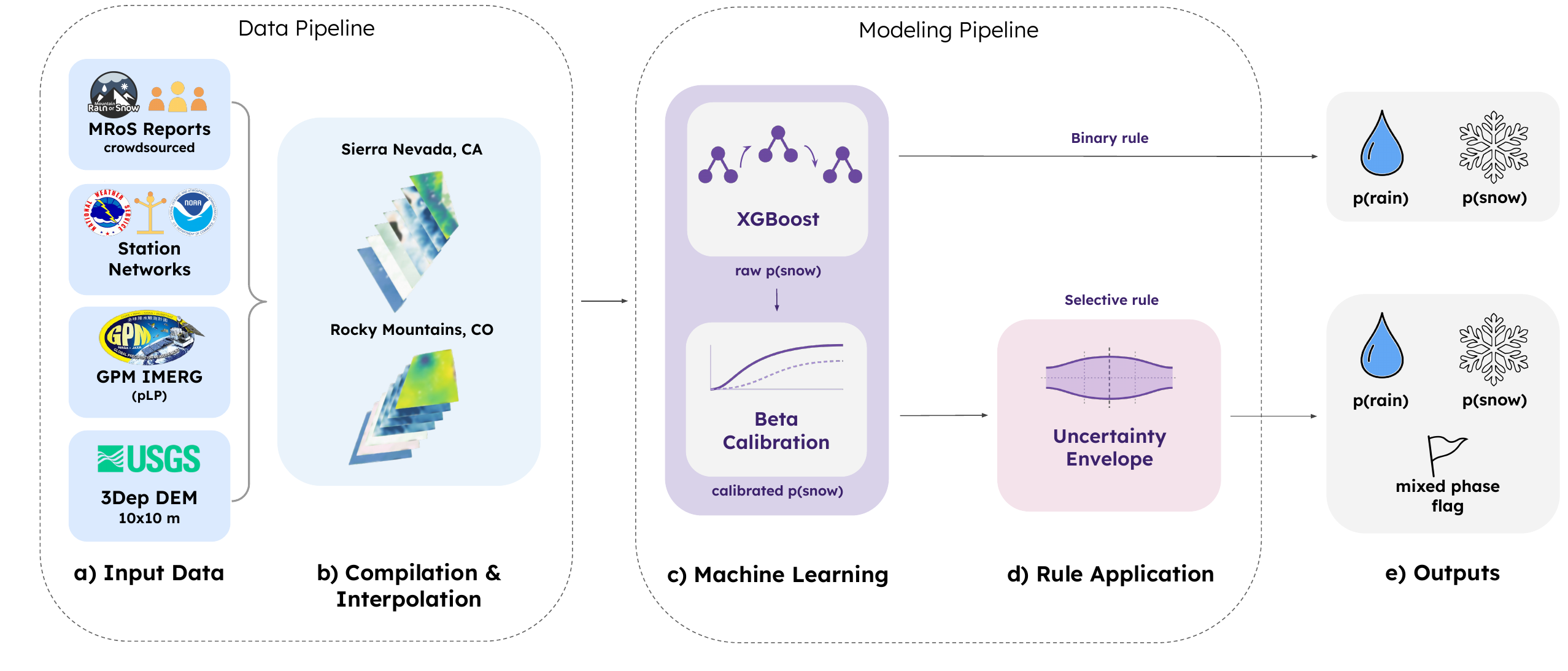}
  \caption{Framework flowchart. (a) Input data: MRoS phase reports, station networks (HADS, LCD, WCC, MADIS), IMERG pLP, and the 3DEP DEM. (b) Compilation and interpolation onto an hourly 1-km grid per domain. (c) XGBoost classifier with beta calibration, producing a calibrated $p(\mathrm{snow})$. (d) Phase assignment under the binary rule (threshold at $p(\mathrm{snow})$ = 0.5) or the selective rule (the uncertainty envelope of Eq.~(\ref{eq:band})). (e) Outputs: $p(\mathrm{rain})$, $p(\mathrm{snow})$, and, under the selective rule, an uncertainty flag.}
  \label{fig:architecture}
\end{figure}

Our framework combines four complementary sources of data (crowdsourced phase reports from MRoS, station meteorology, pLP, and elevation) and interpolates both station meteorology and crowdsourced observations into gridded surfaces, integrating them with resampled pLP and elevation onto a common hourly 1-km grid (section~\ref{sec:data-terrain}; Fig.~\ref{fig:architecture}). Our framework employs these data to train a binary XGBoost model \citep{chen2016} on held-out MRoS rain--snow phase target labels and evaluates it separately in the Sierra Nevada Mountains (SNM) and the Colorado Rocky Mountains (CRM). We designed a set of ablation experiments to assess feature importance and benchmarked against standard phase partitioning methods surveyed by \citet{jennings2025} to assess performance against them. Throughout, we used clustered resampling \citep{kunsch1989,davison1997} to quantify significance and produce confidence intervals.

\subsection{Data processing and quality control}
\label{sec:qc}

\paragraph{Crowdsourced MRoS observations.}
After collecting MRoS reports that had been quality-controlled via the \texttt{rainOrSnowTools} package (section~\ref{sec:data-mros}), we floored the reports to the hour and filtered them to the study window within each domain. Specifically, we removed MRoS reports in months outside of the active reporting season (June through August in SNM, and July through August in CRM). Where two or more reports shared an observer and hour, we kept only the most recent, treating the later submission as a correction of the earlier one. Where unique observers could not be identified, we grouped reports by position rounded to four decimal degrees.

\paragraph{Station meteorology records.}
We screened and re-derived the meteorological data collected through \texttt{rainOrSnowTools} further. We estimated wet-bulb temperature, the most physically informative single predictor of phase, with an empirical formula \citep{stull2011}. When the calculated wet-bulb temperature fell outside of the bounds of the dewpoint and air temperatures, we supplemented with an iterative psychrometric solution in which we calculated saturation vapor pressure via a Magnus form of Tetens' equation \citep{alduchov1996} and used it to solve for missing relative humidity when dewpoint temperature is available. Where a station reported air temperature without humidity, we gap-filled dewpoint and relative humidity at the station using lapse-rate-adjusted inverse distance weighting (IDW) \citep{shepard1968} on neighboring stations, following the \texttt{model\_}\texttt{meteo} procedure in the \texttt{rainOrSnowTools} R package \citep{rainorsnowtools}. Additionally, we removed air and dewpoint temperature values lying more than three interquartile ranges beyond that station's record. We also removed dewpoints exceeding air temperature. Finally, we averaged the remaining data points to one record per station per hour.

\paragraph{IMERG pLP.}
To process IMERG pLP, we reshaped each of the daily files, which contain 48 half-hourly probability fields per 0.1$^{\circ}$ grid cell, to one row per grid cell and timestep, and we removed records outside the study's spatial and temporal windows (section~\ref{sec:domains}). We then averaged the two half-hourly values within each hour, giving one pLP value per grid cell per hour. We reprojected each hourly field from its native 0.1$^{\circ}$ grid onto a finer 1-km grid using bilinear interpolation, where the projection, transform, and array shape were based on the reference DEM in section~\ref{sec:data-terrain}.

\subsection{Spatial interpolation}
\label{sec:interp}

We interpolated all point variables (MRoS precipitation phase, air, dewpoint, and wet-bulb temperatures) to the 1-km analysis grid by kriging via the Python package PyKrige \citep{pykrige}. We selected kriging because, under a fitted semivariogram, it is the best linear unbiased predictor for a spatial field \citep{cressie1993,goovaerts1997}. Since a single hour holds too few observations to constrain the semivariogram parameters, we fitted one semivariogram per variable per domain, drawing a random sample of up to 300 hours from the study period. We interpolated a variable in a given hour only where at least four observations of it were available and left it missing otherwise.

We kriged each variable (see Table~\ref{tab:predictors} for list of predictor variables) according to its physical behavior. For instance, air, dewpoint, and wet-bulb temperatures carry a strong elevation trend, so we incorporated a lapse rate against station elevation each hour \citep{liston2006}, following a similar principle as the elevation-regression step in the Parameter-elevation Relationships on Independent Slopes Model (PRISM) \citep{daly2008}. Then, we kriged their residuals by ordinary kriging and restored the trend using elevation \citep{goovaerts2000,hengl2007}.

Precipitation phase, by contrast, is categorical, so encoding snow, mix, and rain ordinally would impose meaningless arithmetic (i.e., mix would inappropriately represent an average of snow and rain). Phase also varies with elevation because the rain--snow transition follows the freezing level rather than a fixed terrain height \citep{minder2011}, but this signal emerges from the temperature field rather than acting as an independent gradient, so we did not detrend phase against elevation as we did for the temperature variables. We instead converted each MRoS precipitation phase report to one-hot indicators, producing three binary values for each phase report: a snow report became $(p_{\mathrm{rain}}, p_{\mathrm{mix}}, p_{\mathrm{snow}})$ = (0, 0, 1), a rain report (1, 0, 0), and a mix report (0, 1, 0). We then kriged each of these one-hot indicators independently via indicator kriging \citep{journel1983}. At each grid cell, this returns a weighted average of the surrounding indicator values, which we interpret as the local probability that a report there would carry that label (i.e., a cell surrounded by snow reports returns a snow probability near 1). Because kriging does not constrain estimates to the unit interval, we clipped each phase indicator to {[}0,1{]} and normalized them, yielding probability surfaces $p_{\mathrm{snow}}$, $p_{\mathrm{mix}}$, $p_{\mathrm{rain}}$. Figure~\ref{fig:interpolations} in the appendix visualizes these predictor surfaces at one storm timestamp per domain.

\paragraph{Preventing leakage.}
MRoS observations serve as both a predictor and target, so we took care to prevent an observation from predicting itself. Such information ``leakage'' could inflate model skill and feature importance \citep{kaufman2012}. Leakage is a particular risk for spatially interpolated predictors, since an interpolated value at a point is by construction a weighted function of nearby observations \citep{roberts2017,ploton2020}. To prevent this, we computed the MRoS phase predictors by pointwise spatial leave-one-out cross-validation (LOOCV), based on diagnostics for interpolation performance \citep{isaaks1989,cressie1993} and studies handling sparse, autocorrelated datasets \citep{lerest2014,roberts2017}. We removed each report from its hour, re-kriged the three phase indicators from the remaining reports in that hour, and took the resulting snow, rain, and mix probabilities at the withheld report's own coordinates as its predictor values. Each report therefore receives phase predictors constructed entirely from the other observers' reports. Hours holding fewer than five reports yielded no leave-one-out values and were dropped from training.

\begin{table}[!htbp]
  \centering
  \caption{Processed input predictors. All fields were brought to the hourly 1-km analysis grid. Relative humidity (RH) was also interpolated via kriging but only used to derive dewpoint and wet-bulb temperature; it was not supplied to the model as a predictor to avoid redundancy with the other meteorological predictors (section~\ref{sec:ml}).}
  \label{tab:predictors}
  \footnotesize
  \setlength{\tabcolsep}{4pt}
  \renewcommand{\arraystretch}{1.2}
  \begin{tabular}{L{3.3cm}L{2.2cm}L{3.1cm}L{6.2cm}}
    \toprule
    Predictor & Symbol & Source & Processing mechanism \\
    \midrule
    Air temperature & $T_a$ & HADS, LCD, WCC, MADIS &
    QC, hourly averaging per station, hourly lapse-rate detrending
    against station elevation, ordinary kriging of residuals, trend
    restored from the DEM \\[4pt]
    Dew point temperature & $T_d$ & HADS, LCD, WCC, MADIS &
    Gap-filled by lapse-rate-adjusted IDW where humidity was absent;
    then as for $T_a$ \\[4pt]
    Wet-bulb temperature & $T_w$ &
    Derived from $T_a$, $T_d$, RH \citep{stull2011} &
    Derived at the station, then as for $T_a$ \\[4pt]
    Elevation & $E$ & USGS 3DEP DEM &
    Clipped, reprojected, aggregated from 10~m to 1~km by averaging \\[4pt]
    Probability of liquid precipitation & pLP &
    GPM IMERG \citep{huffman2020imerg} &
    Two half-hourly fields averaged to hourly; bilinear resampling from
    $0.1^{\circ}$ to the 1-km DEM grid \\[4pt]
    MRoS indicator of rain, snow, and mix &
    $p_{\mathrm{rain}}$, $p_{\mathrm{snow}}$, $p_{\mathrm{mix}}$ &
    MRoS Network & Indicator kriging, LOOCV at report locations \\
    \bottomrule
  \end{tabular}
\end{table}

\subsection{Machine learning model}
\label{sec:ml}

We framed phase prediction as a binary classification problem and trained a tree-based machine learning model, XGBoost \citep{chen2016}, on MRoS rain--snow labels with a logistic objective that minimizes log-loss. Each phase label carries the eight gridded predictors (air, dewpoint, and wet-bulb temperature, elevation, IMERG pLP, and three MRoS phase probabilities) from Table~\ref{tab:predictors}, sampled at the label's location and hour. We refer to this full eight-predictor configuration as ``XGB-Full'' to distinguish it from the other configurations outlined later in section~\ref{sec:ablation-methods}.

Table~\ref{tab:config} lists the model architecture. The model returns the raw scores for snow and rain, where the score for rain is one minus the score for snow. Calibration converts raw scores into calibrated probabilities (section~\ref{sec:calibration}), which are the framework's primary output. Converting them into a phase label occurs afterward, and section~\ref{sec:mix} describes the two rules we use for that conversion.

Within each domain, we split report labels into training (70\%), validation (15\%), and testing (15\%) sets, randomly stratified by phase. Mixed reports were split the same way but withheld from training. They remain in the validation and test sets, where they are used to evaluate the uncertainty band (section~\ref{sec:mix}), and in the interpolated MRoS surfaces (section~\ref{sec:interp}). The rain--snow set comprises 15,337 reports in SNM (10,735 training, 2,301 validation, 2,301 test) and 3,492 in CRM (2,444 training, 524 validation, 524 test). Mixed reports contribute an additional 320 and 64 to the SNM and CRM test splits, representing 12.2\% and 10.9\% of the subsets, respectively. To account for the dominance of snow in both regions (64\% in SNM, 82\% in CRM), we tuned XGBoost's \texttt{scale\_pos\_weight} parameter by evaluating fourteen candidate weights from 0.05 to 2.0, spaced more finely below 0.5, and selecting the value that minimizes the absolute snow--rain recall gap on the validation set (0.50 for SNM, 0.15 for the more snow-dominant CRM).

\subsubsection{Probability calibration}
\label{sec:calibration}

A classifier can rank cases correctly while still reporting raw scores that do not reflect observed frequencies. Boosted trees are known to do this, compressing scores toward the middle of their range, so extreme scores are less extreme than the underlying frequencies warrant, often requiring correction after training \citep{niculescu2005}. For instance, an output score of 0.9 does not necessarily mean snow occurred in 90\% of such cases. Moreover, the handling of class imbalance described in the previous section can introduce bias. For these two reasons, we calibrated the raw output scores to better match observed rain and snow frequencies (Fig.~\ref{fig:calibration}). Throughout, we distinguish the model's raw \emph{score}, the value returned by XGBoost, from the calibrated \emph{probability} of snow, $p(\mathrm{snow})$.

We fitted two beta calibrations \citep{kull2017} because the relationship between temperature and the frequency of rain and snow changes near freezing. Near freezing (0 to \degC{4} air temperature; \citealp{jennings2025}), rain and snow occur with near equal frequency, and calibrated XGBoost scores compress toward 0.5. Outside this range, temperature classifies phase more reliably, and scores approach 0 or 1 in line with snow frequency. A single curve fitted across both temperature regimes could therefore misplace frequencies near freezing. We divided the calibration by wet-bulb temperature rather than air temperature, because wet-bulb temperature accounts for humidity and is the key variable for separating solid from liquid precipitation \citep{sims2015}. We fitted one curve on observations with \degC{-2} $\le$ $T_w$ $\le$ \degC{2}, which approximates the rain--snow transition range in wet-bulb temperatures reported by \citet{sims2015}, and a second on all others ($T_w < \degC{-2}$ or $T_w > \degC{2}$).

\subsection{Handling mixed phase}
\label{sec:mix}

Mixed precipitation overlaps rain and snow across the same near-surface temperatures \citep{jennings2023mros}, and it can be hard for volunteers to distinguish rain and snow from mixed phase. Studies using crowdsourced phase reports have typically excluded mixed reports \citep{filipiak2023}, reassigned them to rain \citep{yu2024}, split them into their component phases \citep{becker2025}, or classified them as a distinct phase \citep{jennings2023mros}. However, a model trained to predict mixed as a separate class might learn label noise.

We therefore trained the binary XGBoost model on rain and snow alone and, after training, defined an \emph{uncertainty envelope}: a band around $p(\mathrm{snow})$ = 0.5 within which the model abstains rather than assigning or ``committing'' to rain or snow, a form of rejection-aware classification \citep{chow1970,herbei2006,barnes2021,haynes2023,hendrickx2024}. The envelope does not change the output probability; it governs only whether a probability is converted into a phase label. Because rain and snow are hardest to separate near freezing, we let the band widen near \degC{0} wet-bulb temperature. We call its half-width, the distance from 0.5 to each threshold, a Gaussian half-band, h($T_w$), because its widening term follows a Gaussian distribution in wet-bulb temperature:
\begin{equation}
  \begin{aligned}
    h(T_w) &= b + a\,\exp\!\left(-\frac{T_w^{2}}{2\sigma^{2}}\right),\\
    \text{rain threshold} &= 0.5 - h(T_w),\\
    \text{snow threshold} &= 0.5 + h(T_w).
  \end{aligned}
  \label{eq:band}
\end{equation}
The half-width is $b$ far from freezing and widens by $a$ at $T_w = \degC{0}$ (the peak of the Gaussian term), and $\sigma$ sets how quickly the widening decays with $T_w$. We optimized the three band parameters in Eq.~(\ref{eq:band}) on the validation split by a grid search over $b$ in 0.05 to 0.20, $a$ in 0.10 to 0.30, and $\sigma$ in 1.0 to \degC{2.0}. The bound on $\sigma$ follows the transition-zone widths reported by \citet{sims2015} and \citet{jennings2025}. The parameters were fitted independently in both domains, and both converged ($b = 0.20$, $a = 0.15$, $\sigma = 2.0\,^{\circ}\mathrm{C}$). These produced a half-width of 0.35 at \degC{0}, where the model commits only below $p(\mathrm{snow})$ = 0.15 or above 0.85, narrowing to 0.20 away from freezing, where the thresholds sit at 0.30 and 0.70.

We summarize the envelope with two metrics: 1) the \emph{flag rate} describes the share of all observations inside the envelope, reflecting how often the model abstains; 2) the \emph{mix-capture rate} is the share of observer-reported mixed observations inside it, showing whether the model abstains from the right cases. A mix-capture rate above the flag rate means the envelope abstains on mixed events more often than chance, and their ratio shows by how much.

\paragraph{Rule selection.}
Additionally, we define two decision rules that assign phase. A \emph{selective rule} applies the uncertainty envelope of Eq.~(\ref{eq:band}) and returns snow, rain, or an uncertainty flag. A \emph{binary rule} assigns snow where $p(\mathrm{snow})$ $\ge$ 0.5 and rain otherwise, forcing the model to commit on every observation.

\subsection{Evaluation}
\label{sec:eval}

We evaluated the performance of XGB-Full in three ways. First, a benchmark comparison scored the model against eight established partitioning methods, both under the binary rule. Second, an ablation study retrained the model with predictors withheld to quantify each predictor's contribution. Third, we applied the selective rule to examine where the model abstains relative to observer-reported mixed events. We report all metrics with 95\% bootstrap confidence intervals and all comparisons as differences with their own intervals. We also computed each metric on a near-freezing subset, defined as observations with \degC{-2} $\le$ $T_w$ $\le$ \degC{2} \citep{sims2015}.

\subsubsection{Metrics}
\label{sec:metrics}

To evaluate performance, we selected metrics that can be grouped in three categories: whether the phase predicted by the model is correct (phase metrics), whether the probabilities behind that call are informative and calibrated (probability metrics), and whether the model abstains on the cases observers reported as mixed (uncertainty envelope metrics). These are listed and defined in Table~\ref{tab:metrics}.

\begin{table}[!htbp]
  \centering
  \caption{Evaluation metrics. Phase metrics treat snow as the positive class: TP and TN are snow and rain called correctly, FP is rain called snow, FN is snow called rain, and $N$ is the number of rain and snow observations (mixed excluded). Probability metrics use the calibrated probability $p_i$ of snow for observation $i$, with outcome $y_i \in \{0, 1\}$ (1 = snow). Envelope metrics use the band of Eq.~(\ref{eq:band}) and are the only ones computed over all $N_{\mathrm{all}}$ observations, including mixed; $M$ is the number of observer-reported mixed events, $M_{\mathrm{in}}$ those inside the band, and $F$ all observations inside it.}
  \label{tab:metrics}
  \footnotesize
  \setlength{\tabcolsep}{5pt}
  \renewcommand{\arraystretch}{1.25}
  \begin{tabular}{L{3.0cm}L{5.6cm}L{6.4cm}}
    \toprule
    Metric & Description & Definition \\
    \midrule
    \multicolumn{3}{l}{\vrule height 10pt width0pt\relax\emph{Phase metrics}} \\[2pt]
    Accuracy &
    How often the predicted phase matches the observed phase. &
    $(\mathrm{TP}+\mathrm{TN})/N$ \\[4pt]
    Snow recall &
    The share of observed snow that the model identifies. &
    $\mathrm{TP}/(\mathrm{TP}+\mathrm{FN})$ \\[4pt]
    Rain recall &
    The share of observed rain that the model identifies. &
    $\mathrm{TN}/(\mathrm{TN}+\mathrm{FP})$ \\[4pt]
    Macro $F_1$ score &
    Combines each phase's precision and recall into one, then averages
    the two phases equally. &
    Mean of $F_1^{\mathrm{snow}}$ and $F_1^{\mathrm{rain}}$, where
    $F_1^{\mathrm{snow}} =
    2\mathrm{TP}/(2\mathrm{TP}+\mathrm{FP}+\mathrm{FN})$ and
    $F_1^{\mathrm{rain}} =
    2\mathrm{TN}/(2\mathrm{TN}+\mathrm{FP}+\mathrm{FN})$ \\[4pt]
    Critical success index (CSI) &
    The share of observed or predicted events that the model called
    correctly, computed once with snow as the event class and once with
    rain. &
    $\mathrm{TP}/(\mathrm{TP}+\mathrm{FP}+\mathrm{FN})$ \\[4pt]
    Phase bias (\%) &
    Whether a phase is predicted more or less often than it was
    observed. &
    $100\,(n_{\mathrm{pred}}/n_{\mathrm{obs}} - 1)$, per phase \\[4pt]
    \multicolumn{3}{l}{\emph{Probability metrics}} \\[2pt]
    Area under the ROC curve (AUROC) &
    How well the probabilities rank snow above rain. &
    $\Pr(p_i > p_j)$ for a random observed-snow $i$ and observed-rain
    $j$ \\[4pt]
    Brier score &
    How far the stated probabilities lie from the observed outcome. &
    $N^{-1}\sum_{i}(p_i - y_i)^2$ \\[4pt]
    \multicolumn{3}{l}{\emph{Uncertainty envelope metrics}} \\[2pt]
    Mix-capture rate &
    The share of observer-reported mixed events falling inside the
    envelope. &
    $M_{\mathrm{in}}/M$ \\[4pt]
    Flag rate &
    How often the model declines to commit to a phase (abstain). &
    $F/N_{\mathrm{all}}$ \\[4pt]
    Coverage &
    The share of observations the model commits to (one minus the flag
    rate). &
    $1 - F/N_{\mathrm{all}}$ \\
    \bottomrule
  \end{tabular}
\end{table}

\subsubsection{Confidence intervals and significance}
\label{sec:uq}

To produce 95\% confidence intervals for each metric, we bootstrapped the set of test predictions using 5,000 cluster resamples and took the 2.5\textsuperscript{th} and 97.5\textsuperscript{th} percentiles of each recomputed phase, probability, and uncertainty metric. Since MRoS phase observations might overlap within a storm, we resampled clusters \citep{kunsch1989,davison1997} that contain observations sharing a 30 km spatial block and a calendar day. We tested the sensitivity of interval widths to 15-, 30-, and 60-km blocks. We describe a difference as significant when its 95\% confidence interval excludes zero.

\subsubsection{Benchmark methods}
\label{sec:bench-methods}

We compared against the standard precipitation-phase partitioning methods surveyed by \citet{jennings2025} by implementing them as functions of the same gridded predictor fields. We evaluated all methods at the same held-out observation locations and times, using the same interpolated temperature fields. The thresholds include static air-temperature thresholds ($T_{a}$ = 1.0 and $1.5\,^{\circ}\mathrm{C}$), dewpoint thresholds ($T_{d}$ = 0.0 and $0.5\,^{\circ}\mathrm{C}$), and wet-bulb thresholds ($T_{w}$ = 0.0, 0.5, and $1.0\,^{\circ}\mathrm{C}$). We also included a binary logistic regression method used in \citet{jennings2025}:
\begin{equation}
  p(\mathrm{snow}) =
  \frac{1}{1 + \exp\!\left(\alpha + \beta\,T_a + \gamma\,\mathrm{RH}\right)},
  \label{eq:logistic}
\end{equation}
where the coefficients were refitted on each domain's training split (in SNM:
$\alpha = -4.79$, $\beta = 0.35$, $\gamma = 0.05$; in CRM:
$\alpha = -1.49$, $\beta = 0.53$, $\gamma = -0.01$).

Since the benchmark partitioning methods assign or ``commit'' a rain--snow phase on every observation, we ran XGB-Full under the binary rule to ensure that comparisons are made on the same number of observations.

\subsubsection{Ablation design}
\label{sec:ablation-methods}

We used SHapley Additive exPlanations (SHAP) \citep{lundberg2020} to characterize feature importance and inform a selection of predictors for the ablation experiments. This ablation process quantifies the contribution of an individual input feature to model performance by retraining a model while withholding a feature or subset of features and measuring the resulting change in skill \citep{meyes2019,molnar2022}. Our ablation configurations differ only in which predictors they retain. The full eight-predictor configuration is referred to as ``XGB-Full'' (section~\ref{sec:ml}). Table~\ref{tab:ablation} outlines the configurations evaluated per domain. We ran all ablation configurations under the binary rule to isolate the value of feature importance.

% ======================================================================
\section{Results}
\label{sec:results}

\subsection{Model skill}
\label{sec:skill}

XGB-Full's performance under the binary rule is summarized in Table~\ref{tab:bootstrap}. Overall accuracy was nearly identical in both domains (91.2\% in SNM and 91.4\% in CRM), but class balance differed: snow made up 64\% of SNM test observations and 82\% in CRM. Macro $F_1$, which weights the two phase classes equally, separated the domains more clearly (0.905 in SNM, 0.867 in CRM). Near freezing (\degC{-2} $\le$ $T_w$ $\le$ \degC{2}), AUROC fell to almost the same value in both domains (0.922 and 0.920), yet accuracy fell further in CRM (82.7\%) than in SNM (85.6\%). This finding suggests that the model kept ranking snow above rain correctly even as its calibrated calls of rain and snow became less certain near the phase boundary. Additionally, in both SNM and CRM, class weighting brought snow and rain recall within less than 6 percentage points of each other. Compared to low phase biases in SNM, rain bias was higher in CRM because snow observations outnumbered rain and its test set was about a quarter the size of SNM's (524 vs.\ 2,301 observations).

\begin{table}[!htbp]
  \centering
  \caption{XGB-Full performance on the test split under the binary rule, with 95\% cluster-bootstrap intervals. Near-freezing rows use \degC{-2} $\le$ $T_w$ $\le$ \degC{2} ($n$ = 782 in SNM; 179 in CRM). Phase bias is the percentage by which each phase was predicted more (+) or less ($-$) often than it was observed.}
  \label{tab:bootstrap}
  \footnotesize
  \setlength{\tabcolsep}{8pt}
  \begin{tabular}{lcc}
    \toprule
    Quantity & Sierra Nevada Mountains (SNM) &
    Colorado Rocky Mountains (CRM) \\
    \midrule
    Accuracy (\%) & 91.2 (89.9--92.5) & 91.4 (88.4--94.1) \\
    Near-freezing accuracy (\%) & 85.6 (82.9--88.3) & 82.7 (76.4--88.3) \\
    AUROC & 0.965 (0.957--0.972) & 0.965 (0.942--0.982) \\
    Near-freezing AUROC & 0.922 (0.903--0.941) & 0.920 (0.865--0.962) \\
    Macro $F_1$ & 0.905 (0.891--0.920) & 0.867 (0.821--0.906) \\
    Near-freezing macro $F_1$ & 0.855 (0.828--0.882) & 0.820 (0.753--0.877) \\
    Snow recall & 0.923 (0.908--0.938) & 0.925 (0.894--0.953) \\
    Rain recall & 0.893 (0.868--0.916) & 0.865 (0.789--0.930) \\
    Snow phase bias (\%) & $-1.6$ ($-3.5$ to $+0.4$) & $-4.4$ ($-7.8$ to $-1.3$) \\
    Rain phase bias (\%) & $+2.9$ ($-0.7$ to $+6.4$) & $+19.8$ ($+5.6$ to $+37.8$) \\
    \bottomrule
  \end{tabular}
\end{table}

\begin{figure}[!htbp]
  \centering
  \includegraphics[width=0.95\textwidth]{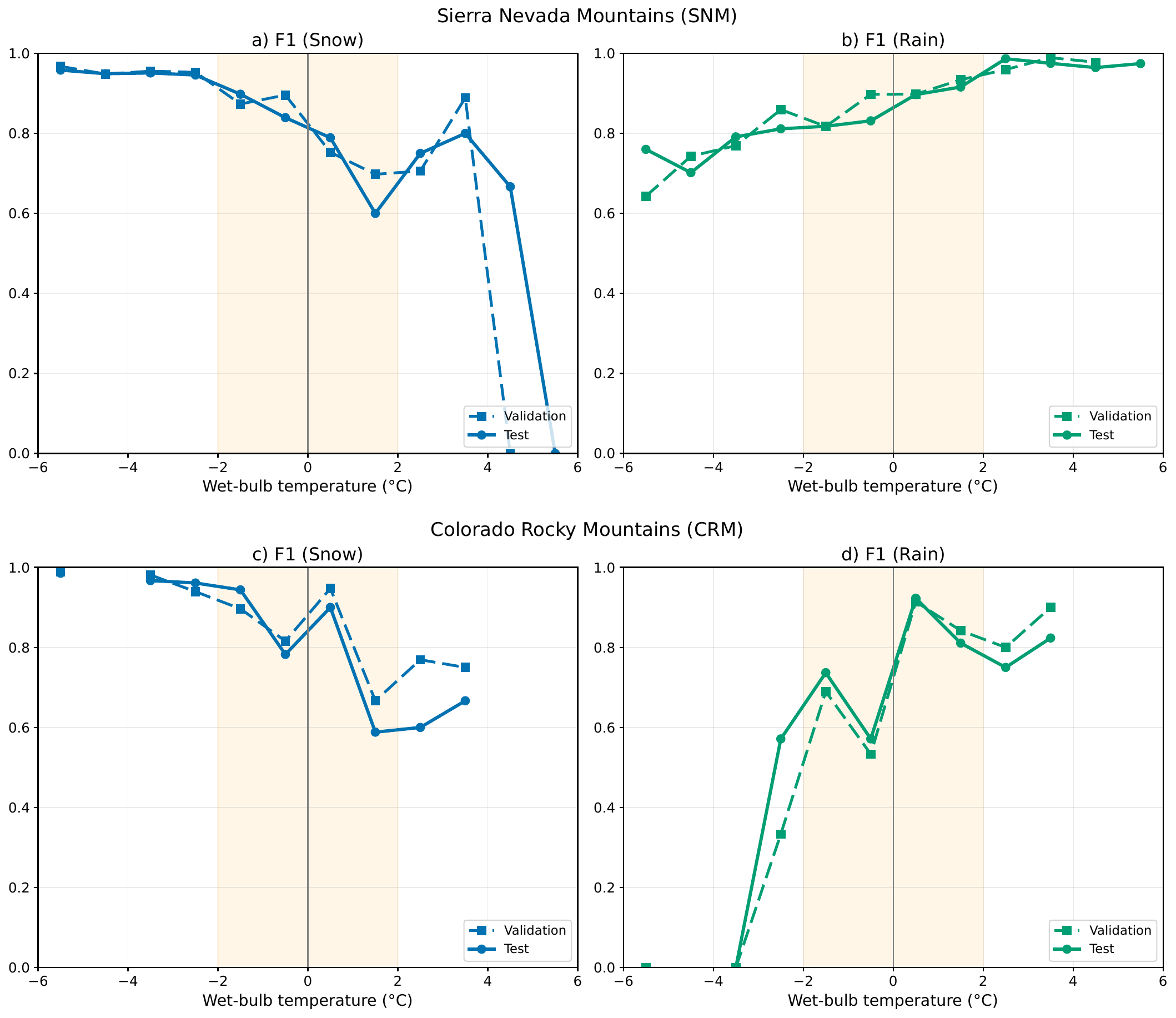}
  \caption{Snow $F_1$ (a, c) and rain $F_1$ (b, d) of XGB-Full in \degC{1} wet-bulb bins, under the binary rule, for SNM (a, b) and CRM (c, d). Dashed lines with squares show the validation split and solid lines with circles show the test split. Orange shading marks near-freezing \degC{-2} $\le$ $T_w$ $\le$ \degC{2}. Bins with fewer than 10 observations, or containing only one phase, are omitted.}
  \label{fig:twet}
\end{figure}

In both domains, each phase's $F_1$ was lowest where that phase was rare: snow $F_1$ fell as temperatures rose above freezing, and rain $F_1$ fell as they dropped below it. Binned by wet-bulb temperature, snow $F_1$ dropped sharply just above \degC{0}, to about 0.6 at $T_w$ $\approx$ \degC{1.5}, while rain $F_1$ exceeded 0.8 from $T_w$ $\approx$ \degC{0.5} upward (Fig.~\ref{fig:twet}). Binned by air temperature (Fig.~\ref{fig:f1-tair}), snow $F_1$ declined more gradually, and snow persisted to higher air temperatures (up to 6.5--\degC{7.5}) than wet-bulb temperatures (3.5--\degC{5.5}), indicating that wet-bulb temperature confines the rain--snow transition to a narrower range. CRM identified the minority phase less reliably than SNM, most clearly for rain at cold temperatures: CRM rain $F_1$ was zero below $T_w$ $\approx$ \degC{-3} and in every air-temperature bin below \degC{0}, whereas SNM rain $F_1$ stayed near 0.7 or higher even at $T_w$ $\approx$ \degC{-5.5}. Validation and test scores agreed closely except in bins with fewer reports at the temperature extremes.

\subsection{Comparison with benchmark methods}
\label{sec:bench-results}

\begin{figure}[!htbp]
  \centering
  \includegraphics[width=0.92\textwidth]{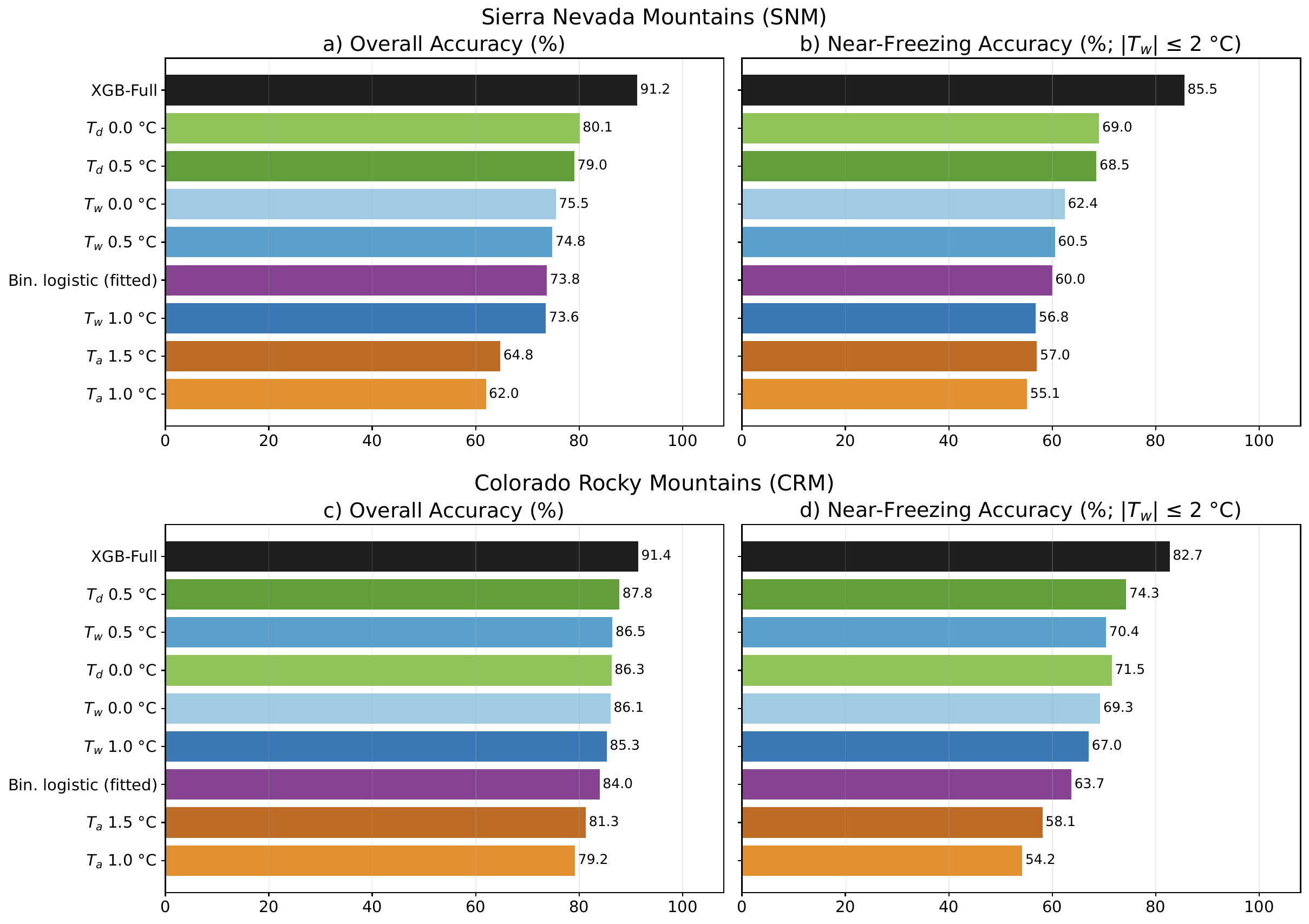}
  \caption{Test-split accuracy of XGB-Full (black) and the eight benchmarks under the binary rule, for SNM (a, b) and CRM (c, d). (a, c) All rain and snow observations. (b, d) The near-freezing subset (\degC{-2} $\le$ $T_w$ $\le$ \degC{2}; $n$ = 782 in SNM and 179 in CRM). Methods are ordered by overall accuracy. Bar colors indicate the predictor family: orange for $T_a$, green for $T_d$, blue for $T_w$, and purple for the logistic benchmark.}
  \label{fig:accuracy-bars}
\end{figure}

XGB-Full was more accurate than all eight benchmark partitioning methods in both domains (Fig.~\ref{fig:accuracy-bars}, Table~\ref{tab:benchmark}) under the binary rule. In SNM, it exceeded the best benchmark ($T_d$ = \degC{0.0}) by 11.1 percentage points overall and 16.5 points near freezing (Fig.~\ref{fig:forest}). In CRM, it exceeded the best benchmark ($T_d$ = \degC{0.5}) by 3.6 points overall and by 8.4 points near-freezing. Benchmark performance across domains was also similar in rank. Dewpoint and wet-bulb thresholds were the most accurate, followed by the binary logistic regression and the air-temperature thresholds.

\begin{figure}[!htbp]
  \centering
  \includegraphics[width=0.95\textwidth]{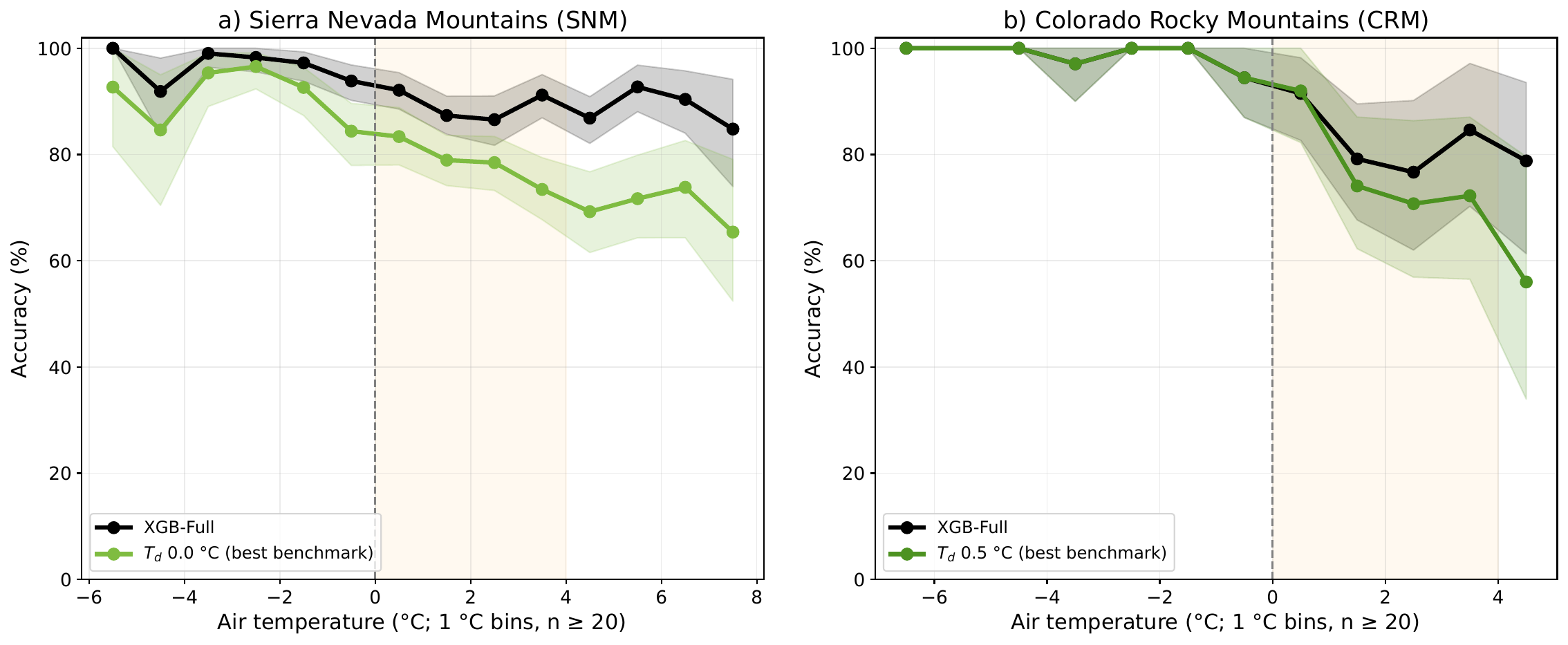}
  \caption{Test-split accuracy by air temperature (\degC{1} bins, $n \ge$ 20) for XGB-Full (black) and each domain's best benchmark (green): (a) SNM, $T_d = \degC{0.0}$; (b) CRM, $T_d = \degC{0.5}$. Lines are bootstrap medians and ribbons are 95\% cluster-bootstrap intervals. Orange shading marks near-freezing air temperature \degC{0}--\degC{4}.}
  \label{fig:tair}
\end{figure}

XGB-Full's advantage over the best benchmark increased with air temperature (Fig.~\ref{fig:tair}). In SNM, both XGB-Full and the best benchmark overlapped in accuracy below about \degC{-1} but began diverging above that, with XGB-Full leading in accuracy. In CRM, both methods overlapped with high accuracy below \degC{0}, but above \degC{1}, XGB-Full maintained a higher accuracy than the best benchmark despite overlapping confidence intervals.

\begin{figure}[!htbp]
  \centering
  \includegraphics[width=0.95\textwidth]{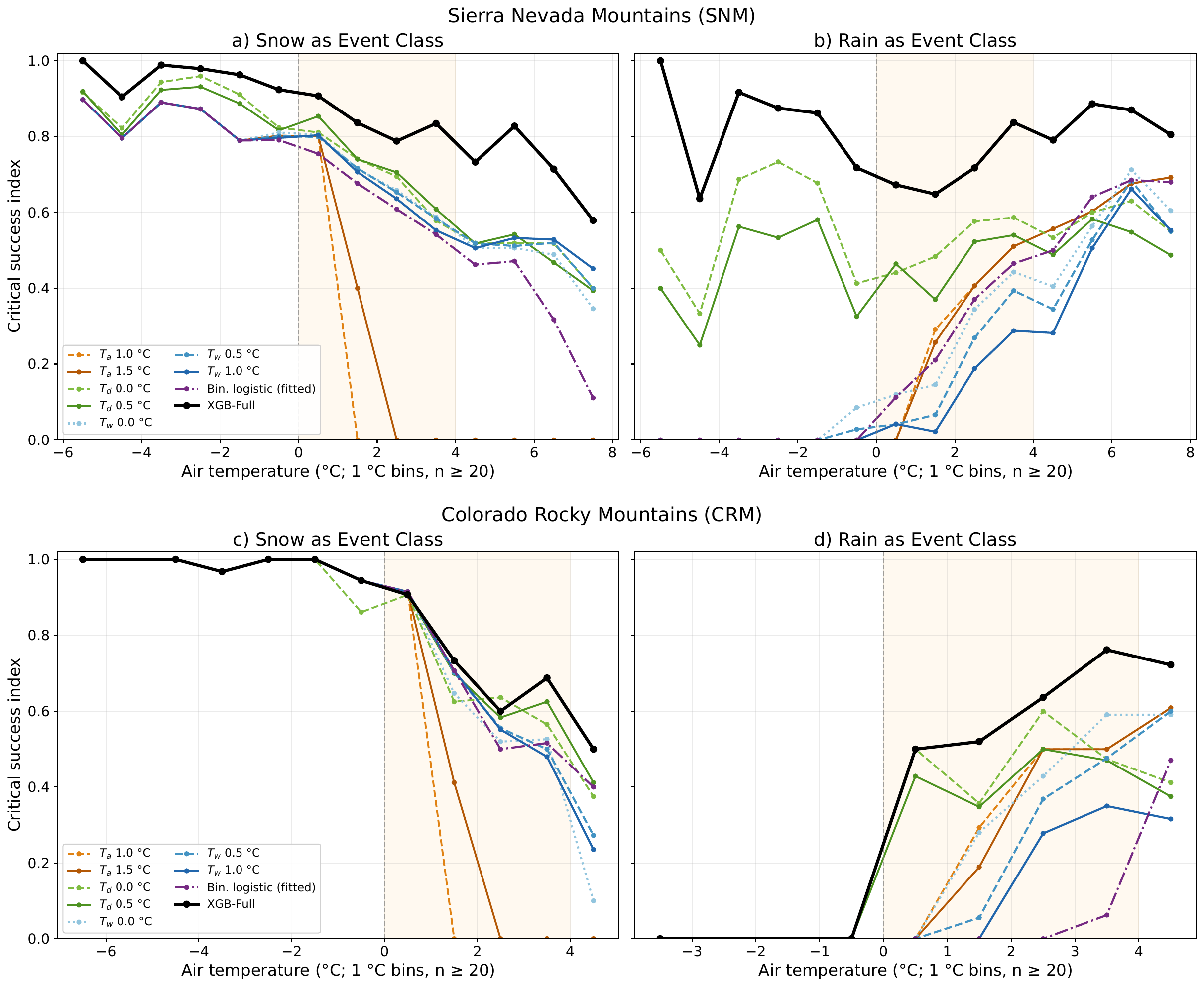}
  \caption{Critical success index in \degC{1} air-temperature bins ($n \ge$ 20) for XGB-Full (thick black) and the eight benchmarks, under the binary rule. Panels (a) and (c) treat snow as the event class and panels (b) and (d) treat rain as the event class; (a, b) are SNM and (c, d) are CRM. Orange shading marks near-freezing air temperature \degC{0}--\degC{4}.}
  \label{fig:csi}
\end{figure}

The critical success index (CSI) shows the air temperatures at which the benchmarks misclassified each phase (Fig.~\ref{fig:csi}). With rain as the event class, the air-temperature, wet-bulb, and logistic thresholds scored near zero below \degC{0} in both domains because they classified almost all subfreezing observations as snow. In SNM, the dewpoint thresholds were the only benchmarks that detected subfreezing rain (CSI $\approx$ 0.25--0.75), while XGB-Full scored higher (CSI $\approx$ 0.65--1.0). In CRM, no method detected rain below \degC{0}. With snow as the event class, CSI decreased above \degC{0} for all methods, and both air-temperature thresholds reached zero by 1.5--\degC{2.5}.

\subsection{Predictor ablation}
\label{sec:ablation-results}

\begin{figure}[!htbp]
  \centering
  \includegraphics[width=0.95\textwidth]{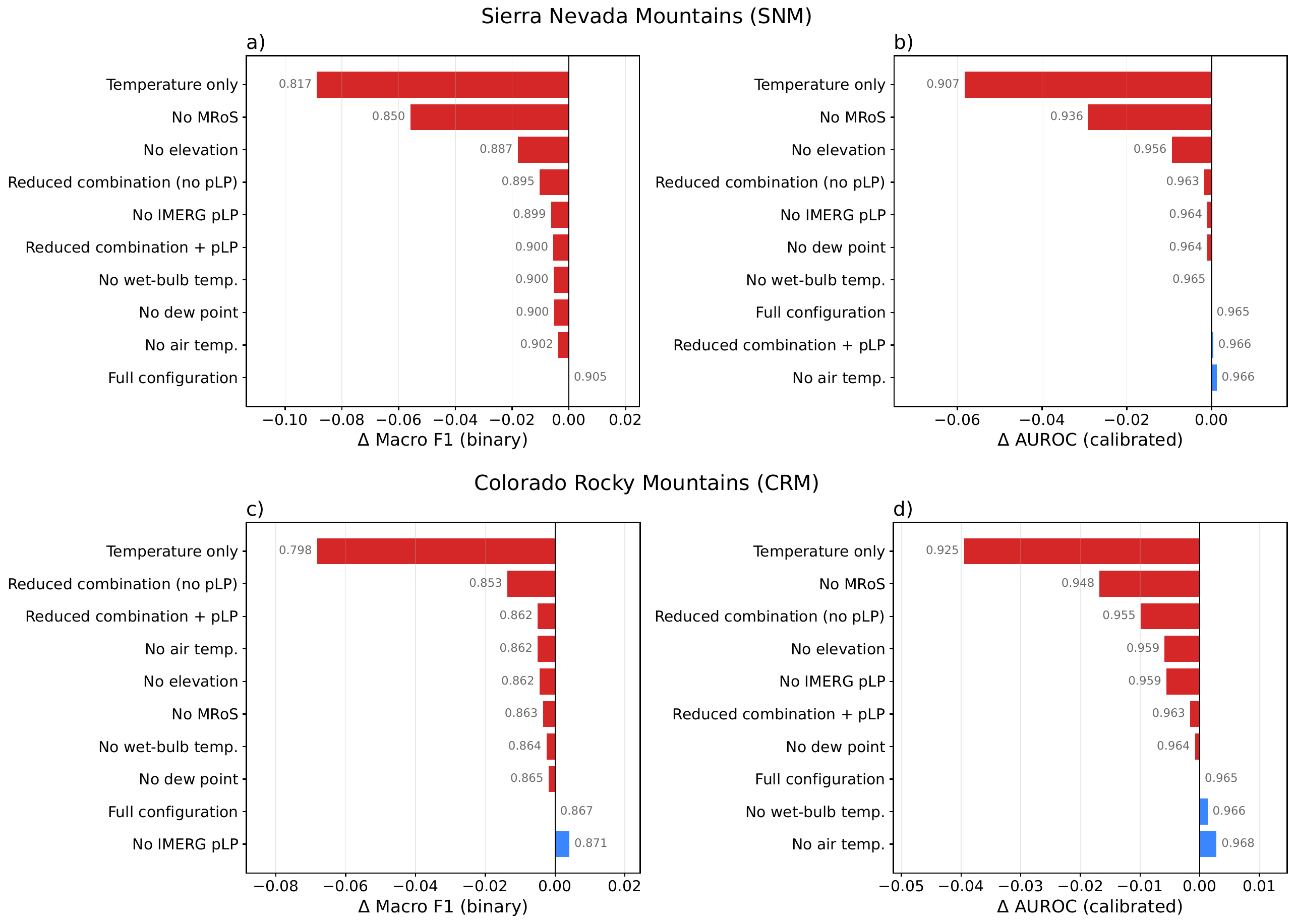}
  \caption{Change in test-split macro $F_1$ (a, c) and calibrated AUROC (b, d) for each ablation configuration relative to XGB-Full, under the binary rule, for SNM (a, b) and CRM (c, d). Red bars are losses and blue bars are gains from the full configuration. The number at each bar tip is that configuration's actual value of macro $F_1$ (a, c) or AUROC (b, d). The full configuration (XGB-Full) was included in the spread for relative context and is represented by an ablation delta of 0.}
  \label{fig:ablation-comparison}
\end{figure}

Restricting the XGBoost model to air, dewpoint, and wet-bulb temperature (removing MRoS, pLP, and elevation together) caused the largest loss of any configuration (Fig.~\ref{fig:ablation-comparison} and Table~\ref{tab:ablation}). Near-freezing accuracy fell to about the best single-threshold benchmark's level in SNM and below it in CRM (69.8\% in SNM, 71.5\% in CRM). Nearly every predictor added beyond this baseline improved AUROC, accuracy, and macro $F_1$ (Table~\ref{tab:ablation}). Among single predictor removals, removing MRoS caused the largest loss in SNM (0.055 macro $F_1$, 0.029 AUROC, 9.6 points of near-freezing accuracy), followed by elevation (0.018, 0.009, 2.7 points) (Figs.~\ref{fig:ablation-comparison} and~\ref{fig:ablation-ci}). In CRM, removing MRoS also caused the largest AUROC loss (0.017) while removing air temperature, elevation, and MRoS individually caused similar macro $F_1$ and accuracy losses.

\begin{figure}[!htbp]
  \centering
  \includegraphics[width=0.95\textwidth]{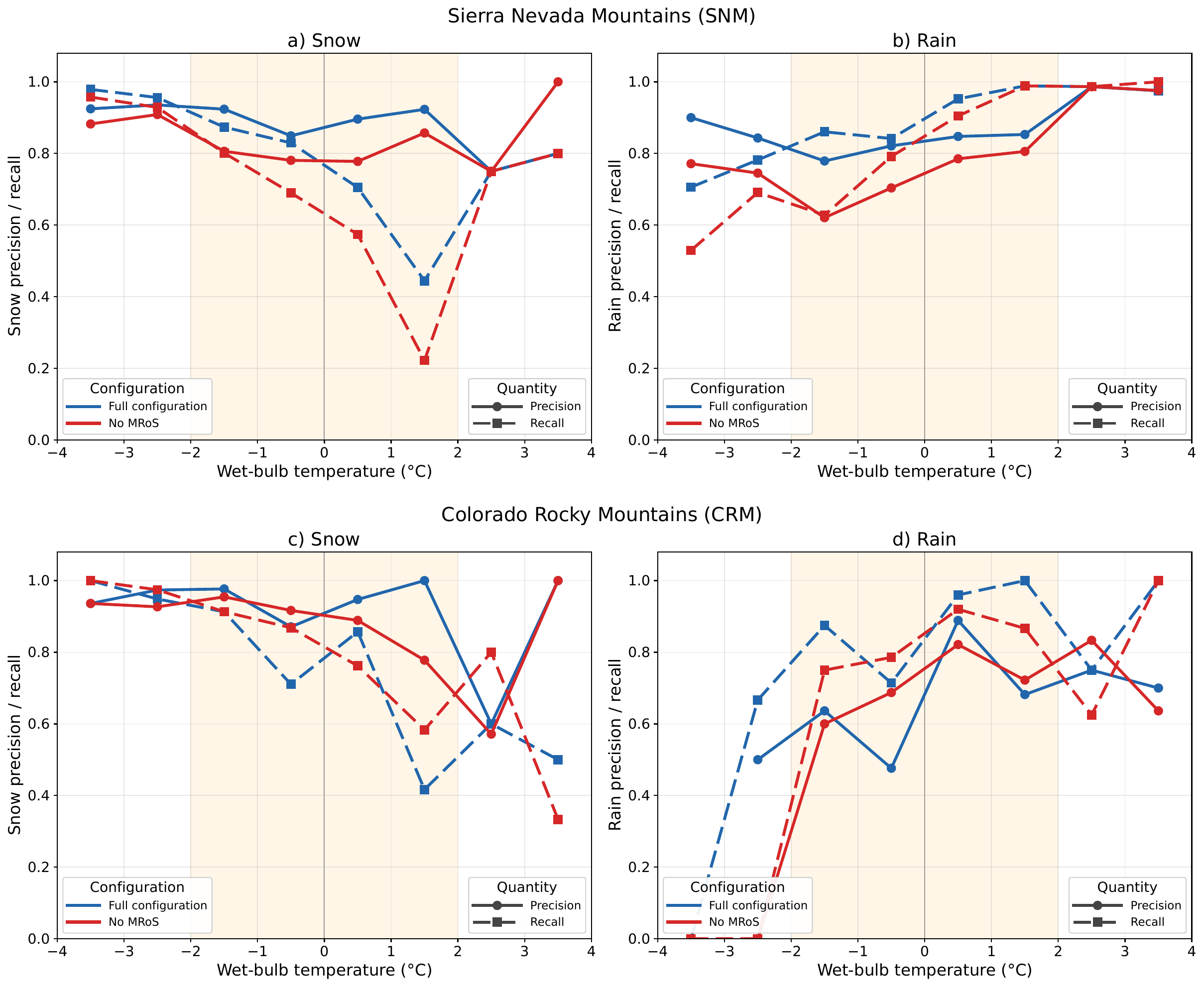}
  \caption{Near-freezing precision (solid lines, circles) and recall (dashed lines, squares) for snow (a, c) and rain (b, d), in \degC{1} wet-bulb bins from $-$4 to \degC{4}. Blue is XGB-Full under the binary rule and red is a similar configuration but without the MRoS surfaces under the binary rule. Panels (a, b) are SNM and (c, d) are CRM. The orange shading highlights the near-freezing wet-bulb temperature range \degC{-2} $\le$ $T_w$ $\le$ \degC{2}.}
  \label{fig:mros-contrib}
\end{figure}

Near freezing, removing the MRoS predictors reduced accuracy in SNM from 85.6\% to 76.0\% without changing it as much in CRM (82.7\% to 84.4\%). In SNM, the MRoS predictors improved the classification of snow above $T_w$ $\approx$ \degC{-1.5} (Fig.~\ref{fig:mros-contrib}). Without them, snow recall at $T_w$ $\approx$ \degC{1.5} decreased from 0.44 to 0.22, while snow precision remained at or above 0.78. The model without MRoS predictors therefore classified more observed snow as rain, lowering rain precision throughout the near-freezing range. In CRM, the MRoS predictors increased rain recall at most wet-bulb temperatures. However, they also decreased snow recall at $T_w$ $\approx$ \degC{-0.5} (from 0.87 to 0.71) and at $T_w$ $\approx$ \degC{1.5} (from 0.58 to 0.42). The MRoS predictors improved the overall ranking of snow and rain, as measured by AUROC, but under the binary rule, they also caused some observed snow to be classified as rain. Because CRM's near-freezing sample was small ($n$ = 179), these bin-level differences may reflect sampling noise.

\subsection{Uncertainty envelope}
\label{sec:envelope-results}

This section reports results under the selective rule, which allows the model to abstain from making a distinct phase call and applies the uncertainty envelope to calibrated output probabilities (section~\ref{sec:mix}). Table~\ref{tab:selective} reports the performance metrics of XGB-Full with the uncertainty envelope applied.

\begin{figure}[!htbp]
  \centering
  \includegraphics[width=0.98\textwidth]{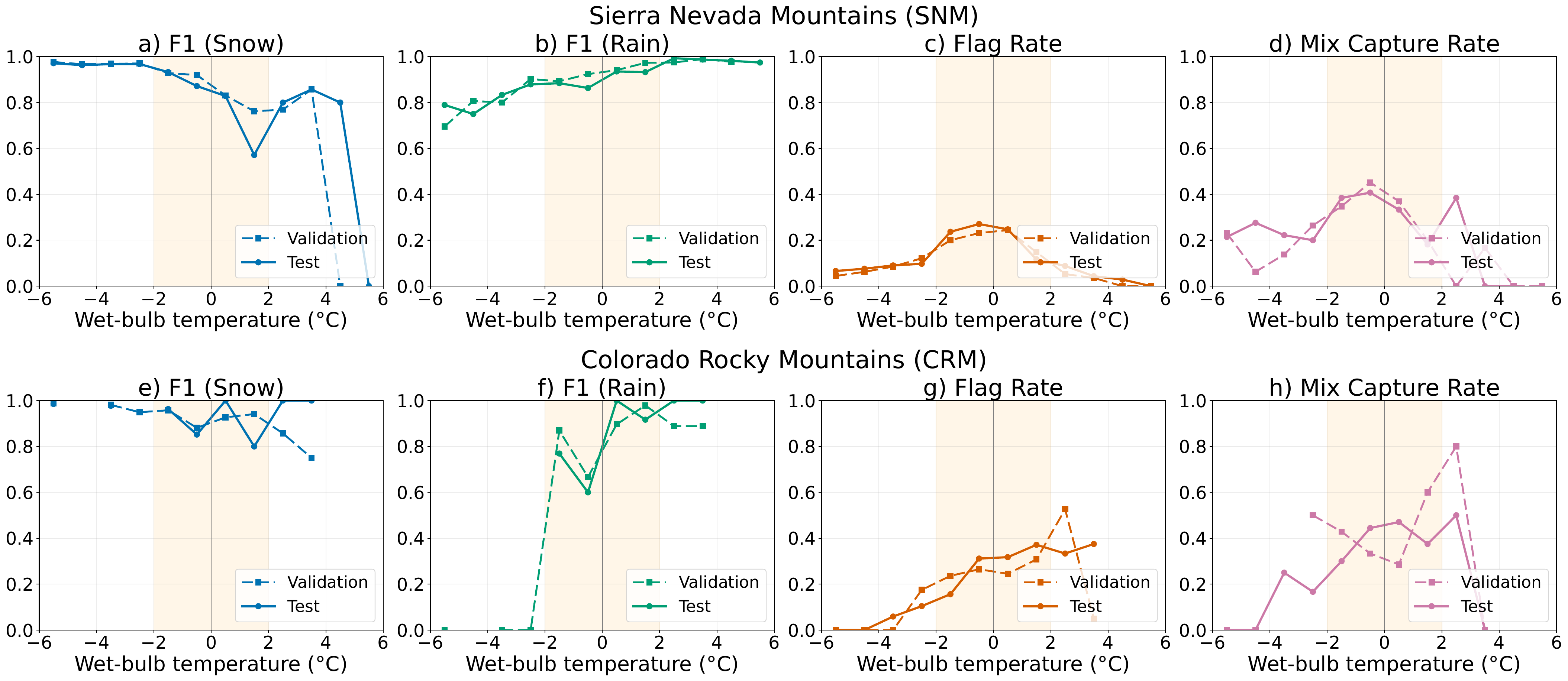}
  \caption{XGB-Full under the selective rule, in \degC{1} wet-bulb bins, for SNM (a--d) and CRM (e--h). (a, e) Snow $F_1$ and (b, f) rain $F_1$, computed only on the observations the model committed to. (c, g) Flag rate: the share of all observations, mixed included, that fall inside the envelope. (d, h) Mix-capture rate: the share of observer-reported mixed events that fall inside the envelope. Dashed lines show validation results and solid lines show test results. The orange shading highlights the near-freezing wet-bulb temperature range \degC{-2} $\le$ $T_w$ $\le$ \degC{2}.}
  \label{fig:selective-twet}
\end{figure}

Allowing the model to abstain increased accuracy on committed observations from 91.2\% to 94.2\% in SNM and from 91.4\% to 96.3\% in CRM (Tables~\ref{tab:bootstrap} and~\ref{tab:selective}). Near freezing, coverage decreased from 89.5\% to 79.3\% in SNM and from 88.4\% to 75.4\% in CRM, and accuracy increased by 3.8 and 7.7 percentage points. $F_1$ values for each phase under the selective rule were higher than under the binary rule in most wet-bulb bins (Fig.~\ref{fig:selective-twet} compared to Fig.~\ref{fig:twet}). The exception was snow $F_1$ at $T_w$ $\approx$ \degC{1.5} in SNM, which decreased from 0.60 to 0.57. At this temperature, the envelope spanned $p(\mathrm{snow})$ $\approx$ 0.19--0.81, suggesting that most snow classified as rain in this bin had a low $p(\mathrm{snow})$ and could not be flagged.

\begin{table}[!htbp]
  \centering
  \caption{XGB-Full performance on the test split under the selective rule, with 95\% cluster-bootstrap intervals. Accuracy, macro $F_1$, and recall are computed only on observations outside the envelope, where the model assigns a phase. Flag rate, mix-capture rate, and coverage are computed over rain and snow observations. AUROC does not depend on the decision rule, so it repeats the values in Table~\ref{tab:bootstrap}.}
  \label{tab:selective}
  \footnotesize
  \setlength{\tabcolsep}{8pt}
  \begin{tabular}{lcc}
    \toprule
    Quantity & Sierra Nevada Mountains (SNM) &
    Colorado Rocky Mountains (CRM) \\
    \midrule
    Accuracy (\%) & 94.2 (93.1--95.3) & 96.3 (94.4--98.0) \\
    Near-freezing accuracy (\%) & 89.4 (86.8--91.7) & 90.4 (84.9--95.2) \\
    AUROC & 0.965 (0.957--0.972) & 0.965 (0.942--0.982) \\
    Near-freezing AUROC & 0.922 (0.903--0.941) & 0.920 (0.865--0.962) \\
    Macro $F_1$ & 0.937 (0.925--0.949) & 0.932 (0.895--0.962) \\
    Near-freezing macro $F_1$ & 0.892 (0.866--0.915) & 0.896 (0.837--0.948) \\
    Snow recall & 0.955 (0.942--0.966) & 0.974 (0.955--0.990) \\
    Rain recall & 0.919 (0.896--0.940) & 0.904 (0.825--0.968) \\
    Flag rate (\%) & 12.9 (11.4--14.4) & 13.9 (10.7--17.4) \\
    Near-freezing flag rate (\%) & 23.3 (20.3--26.3) & 27.8 (21.1--35.3) \\
    Mix-capture rate (\%) & 30.0 (24.4--35.6) & 32.8 (21.2--45.3) \\
    Near-freezing mix-capture rate (\%) & 35.4 (27.3--43.6) & 40.9 (26.3--56.8) \\
    Coverage (\%) & 89.5 (88.1--90.9) & 88.4 (85.0--91.5) \\
    Near-freezing coverage (\%) & 79.3 (76.1--82.2) & 75.4 (67.5--82.5) \\
    \bottomrule
  \end{tabular}
\end{table}

Under the selective rule, the envelope flagged 12.9\% of test observations in SNM and 13.9\% in CRM. These rates are close to the observed mixed fractions of 12.2\% and 10.9\% in SNM and CRM, respectively. In SNM, the flag rate peaked within \degC{1} of freezing (Fig.~\ref{fig:selective-twet}). In CRM, it increased from near zero below \degC{-4} to 30--37\% between $-$0.5 and \degC{3.5}, the same range in which CRM's binary-rule snow $F_1$ decreased (Fig.~\ref{fig:twet}).

\begin{figure}[!htbp]
  \centering
  \includegraphics[width=0.95\textwidth]{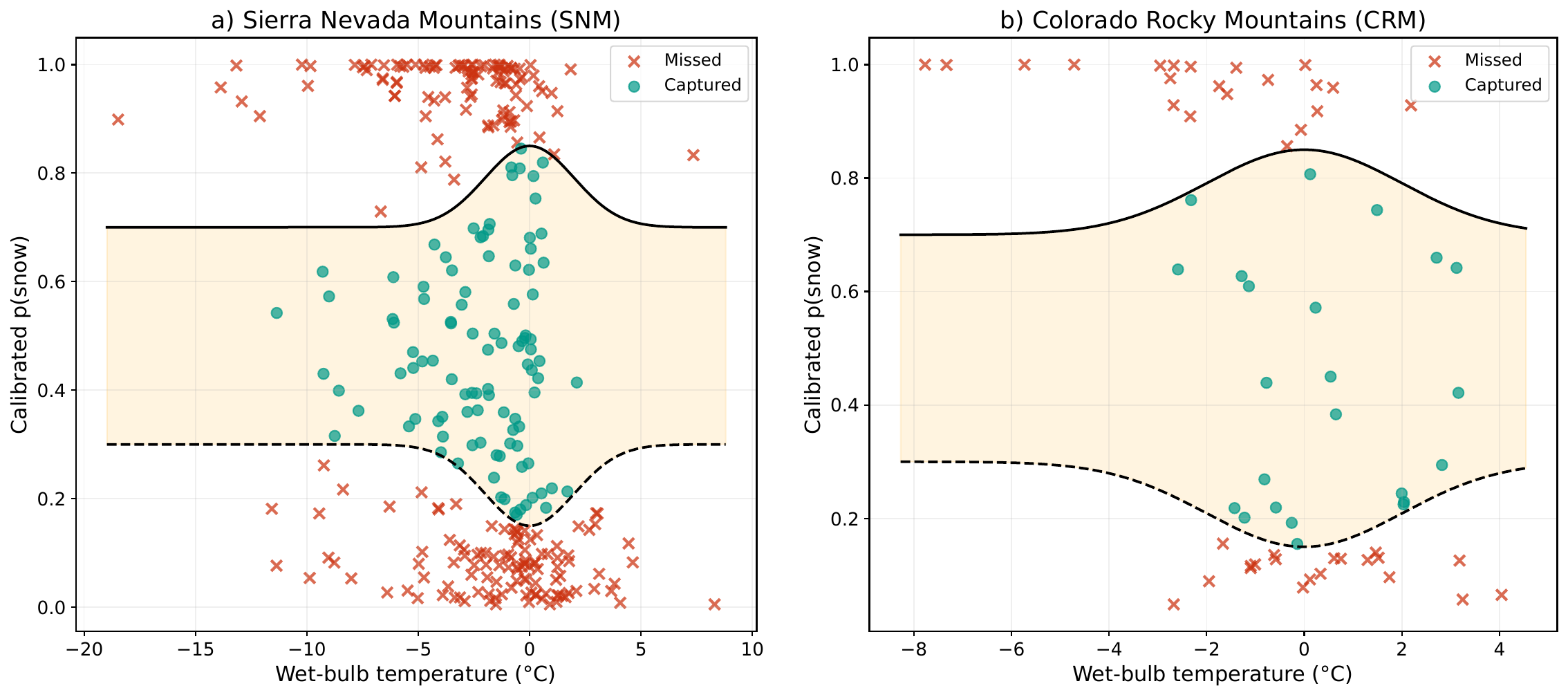}
  \caption{Calibrated $p(\mathrm{snow})$ of each observer-reported mixed event in the test split against wet-bulb temperature, for (a) SNM and (b) CRM. The solid and dashed curves are the snow and rain thresholds of Eq.~(\ref{eq:band}), and the shaded region between them is the uncertainty envelope. Teal circles are events inside the envelope (captured) and red crosses are events outside it (missed).}
  \label{fig:band}
\end{figure}

The envelope captured 30.0\% of mixed events in SNM and 32.8\% in CRM, both of which are twice that of the domain's associated flag rates (Table~\ref{tab:selective}). Most missed events (77\% of missed events in SNM and 63\% in CRM) had a calibrated $p(\mathrm{snow})$ below 0.1 or above 0.9 (Fig.~\ref{fig:band}), and they were split evenly between the snow and rain sides of the envelope. The model therefore classified most mixed reports as confidently as it classified rain and snow without systematically favoring either phase. Many of these reports came from conditions far from freezing. For instance, in SNM, 43\% of mixed reports occurred at $T_w <$ \degC{-2}, where the model predicted snow with high confidence. Widening the envelope captured more mixed events but introduced a tradeoff of flagging more observations. Increasing the half-width by 0.10 raised mix capture to about 51\% in SNM and 63\% in CRM while flagging 23\% and 27\% of all observations in SNM and CRM, respectively.

% ======================================================================
\section{Discussion}
\label{sec:discussion}

Across both mountain domains, information beyond near-surface temperature improved phase prediction, most of all near freezing. With temperature alone, the model did no better than a single threshold. Adding interpolated crowdsourced reports, probability of liquid precipitation (pLP), and elevation improved model performance beyond each benchmark, and the two domains exhibited similar performance but through different predictors. The uncertainty envelope abstained about as often as observers reported mixed precipitation, though mostly on different events. The sections below interpret these findings and consider what they mean for hydrologic modeling and for the networks that supply the observations.

\subsection{The value of added predictors}
\label{sec:disc-predictors}

Near freezing, temperature alone was not enough to accurately classify phase. With only air, dewpoint, and wet-bulb temperature as inputs, our model performed no better than the best partitioning threshold in either domain. \citet{jennings2025} found a similar ceiling on accuracy across three machine-learning architectures, attributing limits to the predictor set itself rather than to model architecture and recommending that future work expand model inputs instead of further tuning. \citet{lang2023} reached a parallel conclusion for winter precipitation type: their gradient-boosted model outperformed numerical guidance from the European Centre for Medium-Range Weather Forecasts (ECMWF) Integrated Forecasting System (IFS) only once it was given reanalysis fields describing conditions around each station. Our own findings supplement these conclusions in that adding elevation, probability of liquid precipitation (pLP), and crowdsourced phase surfaces improved precipitation phase predictions, particularly at near-freezing temperatures (section~\ref{sec:ablation-results}).

Crowdsourced reports supply information that other observing systems (e.g., automated weather stations and disdrometers) lack near freezing \citep{fehlmann2020,bedardtherrien2025}. Previous studies have used crowdsourced reports to verify precipitation-type guidance \citep{elmore2015,chen2016mping}, as labels for phase classifiers \citep{filipiak2023,jennings2025}, and as point observations in numerical weather prediction \citep{madaus2017,sgoff2022}. We instead interpolated MRoS reports into continuous surfaces, withholding each report from the surface at its own location. In both domains, adding crowdsourced predictors improved overall accuracy relative to models without them, and removing them reduced performance most in SNM, mainly near freezing. In CRM, removing the crowdsourced surfaces lowered AUROC but slightly raised near-freezing accuracy, which may reflect sampling noise given the small test set ($n$ = 179 near-freezing observations). SNM had over four times as many reports as CRM, so report density may have contributed, but the regions also differ in climate and hydrology. Isolating these effects would require a third domain with intermediate report density and similar regional characteristics.

In CRM, where crowdsourced MRoS reports were sparse, IMERG pLP mattered for ranking near-freezing cases. Removing it cost as much near-freezing AUROC as removing the MRoS surfaces. On its own, it did not change CRM's near-freezing accuracy, and in SNM its contribution was smaller than that of elevation or MRoS. \citet{yu2024} compared using IMERG pLP alone against 39,680 MRoS reports across the contiguous U.S. and found that it missed subfreezing rainfall and snowfall above \degC{2}, highlighting the limits of using IMERG near freezing without supplementary data or machine learning techniques as we used here.

\subsection{Mixed precipitation phase and model uncertainty}
\label{sec:disc-mix}

The uncertainty envelope we constructed functions as a selective classifier that abstains when phase is ambiguous, and it helped us explore whether the model's uncertainty near freezing corresponds to the mixed precipitation that observers report. \citet{chow1970} showed that the optimal rule declines to classify whenever the maximum posterior probability falls below a threshold that depends on calibrated probabilities, which informed the calibration in our design. We took this a step further by conditionally widening the threshold near-freezing wet-bulb temperatures. Abstention has been used before, both as a way of identifying which predictions a model should be trusted on \citep{barnes2021} and as a formal evaluation framework in which error is tracked against the fraction of least certain cases withheld \citep{haynes2023}. Here, we used it for a different purpose: comparing where the model is uncertain with where observers report mixed phase.

In both domains, the model abstained about as often as observers reported mixed precipitation. This agreement was unexpected because nothing in training targeted mixed precipitation. However, the model did not abstain on the same events; it flagged only about a third of reported mixed cases and assigned confident probabilities to the rest. If mixed precipitation occupied a distinct zone between rain and snow, the model would have abstained on those events. Model uncertainty thus matched mixed precipitation in frequency but not in individual events.

This mismatch might reflect the physics of the rain--snow transition. Using a radar-based disdrometer network in eastern Canada, \citet{bedardtherrien2025} found that solid, liquid, and mixed precipitation overlap across air temperatures of roughly 0--\degC{4}, and that mixed precipitation never exceeded a 44\% probability of occurrence. Mixed events are therefore scattered among conditions where rain or snow is still more likely, so a model would not be expected to abstain on them specifically. Reporting error in MRoS may also have contributed to the discrepancy between frequency and event-based capture of mixed reports, since crowdsourced reports can over-represent some precipitation types \citep{reeves2016}. These results suggest that mixed precipitation is better treated as an independent check on model uncertainty than as a separate class.

\subsection{Implications for hydrologic modeling and operational use}
\label{sec:disc-implications}

Our model outputs a calibrated probability of snow in addition to a phase label, offering additional information for downstream hydrologic predictions. Single-threshold methods create hard decision boundaries, sorting precipitation into rain or snow without propagating uncertainty into a hydrologic model. Probabilistic phase estimates allow the receiving model to split precipitation between rain and snow in proportion to that probability or carry the ambiguity into its own uncertainty estimate. Partitioning precipitation fractionally is an established practice in hydrology \citep{kienzle2008,sims2015}. What differs here is that the probability is partly learned from observations of the phase that reached the ground rather than specified as a function of temperature, so it can vary spatially in ways a fitted curve cannot.

We have not tested whether this improves a hydrologic simulation. \citet{wang2019} replaced Noah-MP's partitioning scheme with a wet-bulb formulation and demonstrated improved simulated snow water equivalent, with the largest improvements in the drier western mountains, including the Sierra Nevada and Colorado Rockies. Given that the choice of partitioning changes simulated accumulation and melt \citep{jennings2019sensitivity}, forcing a snow model with our probability fields and comparing simulated snow water equivalent against observations would establish whether an improvement at the rain--snow boundary survives into simulated snowpack.

The optional uncertainty envelope adds further operational value. Where standard partitioning methods return a phase prediction without uncertainty estimates, our envelope flags the observations where the model itself did not commit. The flag could be used in many ways, and here we present two examples: 1) a forecaster or water manager could use it to mark where an automated phase estimate should not be relied on alone; 2) a hydrologic model could partition precipitation fractionally in flagged cells and assign a single phase elsewhere. Meanwhile, the width of the envelope could be tuned to determine how conservative the flag should be.

\subsection{Limitations}
\label{sec:limits}

Our training, validation, and testing splits were randomized and stratified, preserving the distribution of meteorological states across subsets but permitting observations from the same storm to appear in training and test sets. The reported skill may therefore be optimistic for unseen storm events or meteorological conditions. \citet{lang2023} raised a similar concern for spatially autocorrelated station data. Spatially blocked splits would avoid this problem, but at our sample sizes they left the calibration subsets too small to fit stably.

The MRoS phase labels carried their own uncertainty as well. MRoS reports are opportunistic, depending on when and where volunteers are available to send precipitation phase reports. We found that SNM's reports were bimodal in elevation, rain-dominated near 1,500~m, and snow-dominated near 1,950~m, whereas CRM's peaked near 1700~m. They tended to cluster along road corridors, near population centers, and during daylight hours. Each interpolated surface is therefore best constrained where stations and observers exist \citep{bertoncini2025}, though \citet{chen2016mping} found comparable clustering in mPING coverage without a corresponding loss of skill.

Several other limitations remain. First, all predictors describe near-surface conditions and cannot represent the temperature profile that governs melting and refreezing as precipitation falls \citep{sims2015}. Second, the 1-km hourly grid cannot resolve phase transitions at finer scales. Third, the small CRM sample limited what the ablation experiments could resolve. Finally, with only two domains, we cannot establish how the framework performs in other climates or under other patterns of volunteer participation. Testing it in additional regions with different climatology and participation patterns would be an important next step.

% ======================================================================
\section{Conclusions}
\label{sec:conclusions}

In this study, we tested whether adding novel predictors to a machine learning framework could improve precipitation phase classification, particularly at temperatures near freezing. Our framework aggregates crowdsourced precipitation phase reports, station meteorology, reanalysis-derived probability of liquid precipitation, and elevation onto a common hourly 1-km grid and trains a binary XGBoost classifier. Applied to California's Sierra Nevada Mountains (SNM) and Colorado's Rocky Mountains (CRM), the model achieved 91.2\% and 91.4\% accuracy, respectively, exceeding all eight benchmark partitioning methods in both domains. Its advantage was largest near freezing, where it was significant in SNM ($+$16.5 points over the best benchmark) and positive but exhibited uncertainty in CRM ($+$8.4 points, 95\% CI $-$0.6 to 16.9). Our uncertainty envelope flagged observations at rates consistent with mixed precipitation occurrences, but did not flag most individual mixed reports. Restricting the model to near-surface temperature variables (air, dewpoint, and wet-bulb temperatures) reproduced the accuracy ceiling reported in prior threshold-based and machine-learning studies, indicating that temperature alone does not adequately categorize phase near freezing, regardless of the algorithm applied to it.

These patterns held in both domains despite their different climates and observations. The crowdsourced reports improved performance where they were most dense (i.e., SNM), and other added predictors (pLP and terrain) may have compensated where reports were fewer (i.e., CRM). These findings support designing phase prediction models around predictors that introduce spatial continuity and information beyond near-surface temperature, combined with calibrated probabilities and the option to abstain rather than force a binary rain--snow classification. Whether this approach extends to other mountain ranges, improves downstream hydrologic simulations, or functions similarly on other citizen-science or gridded datasets remain open questions for future work.

%%%%%%%%%%%%%%%%%%%%%%%%%%%%%%%%%%%%%%%%%%%%%%%%%%%%%%%%%%%%%%%%%%%%%
% ACKNOWLEDGMENTS
%%%%%%%%%%%%%%%%%%%%%%%%%%%%%%%%%%%%%%%%%%%%%%%%%%%%%%%%%%%%%%%%%%%%%
\section*{Acknowledgments}
We give special thanks to Zeed Almelhem, who was instrumental in maintaining the MRoS database, creating a new real-time dashboard, and supporting the early stages of the project. We also thank Monica Arienzo, Anne Heggli, Anne Nolin, and Katherine Moore Powell for their time spent supporting the work during group discussions. We are grateful to the MRoS community observers, whose contributions made this work possible. Community engagement, data collection, and analysis were funded by NASA under grants 80NSSC21K0855 and 80NSSC22K1916, issued through the Citizen Science for Earth Systems Program (CSESP). The authors declare no conflicts of interest.

%%%%%%%%%%%%%%%%%%%%%%%%%%%%%%%%%%%%%%%%%%%%%%%%%%%%%%%%%%%%%%%%%%%%%
%  AVAILABILITY STATEMENT
%%%%%%%%%%%%%%%%%%%%%%%%%%%%%%%%%%%%%%%%%%%%%%%%%%%%%%%%%%%%%%%%%%%%%
\section*{Availability Statement}
Code used for data processing, model training, and evaluation is available at \url{https://github.com/emmaaagolub/MRoS-phase-prediction}. The data are available through Zenodo at \url{https://doi.org/10.5281/zenodo.23022221}. To protect observer privacy, latitude and longitude in the MRoS observational data are truncated to 4 decimal places. Full-precision locations can be requested from the corresponding author or at rainorsnow@dri.edu. Real-time crowdsourced precipitation-phase observations are also available from the Mountain Rain or Snow dashboard (\url{https://realtime.rainorsnow.org/}), and additional observations can be collected with the \texttt{rainOrSnowTools} R package (\url{https://github.com/LynkerIntel/rainOrSnowTools}; \citealp{rainorsnowtools}).

\clearpage

%%%%%%%%%%%%%%%%%%%%%%%%%%%%%%%%%%%%%%%%%%%%%%%%%%%%%%%%%%%%%%%%%%%%%
% APPENDICES
%%%%%%%%%%%%%%%%%%%%%%%%%%%%%%%%%%%%%%%%%%%%%%%%%%%%%%%%%%%%%%%%%%%%%
\appendix
\section*{Appendix: Supplementary Figures and Tables}
%% Figures and tables in the appendix are numbered A1, A2, ...
\renewcommand{\thefigure}{A\arabic{figure}}
\renewcommand{\thetable}{A\arabic{table}}
\setcounter{figure}{0}
\setcounter{table}{0}

\begin{figure}[!htbp]
  \centering
  \includegraphics[width=0.92\textwidth]{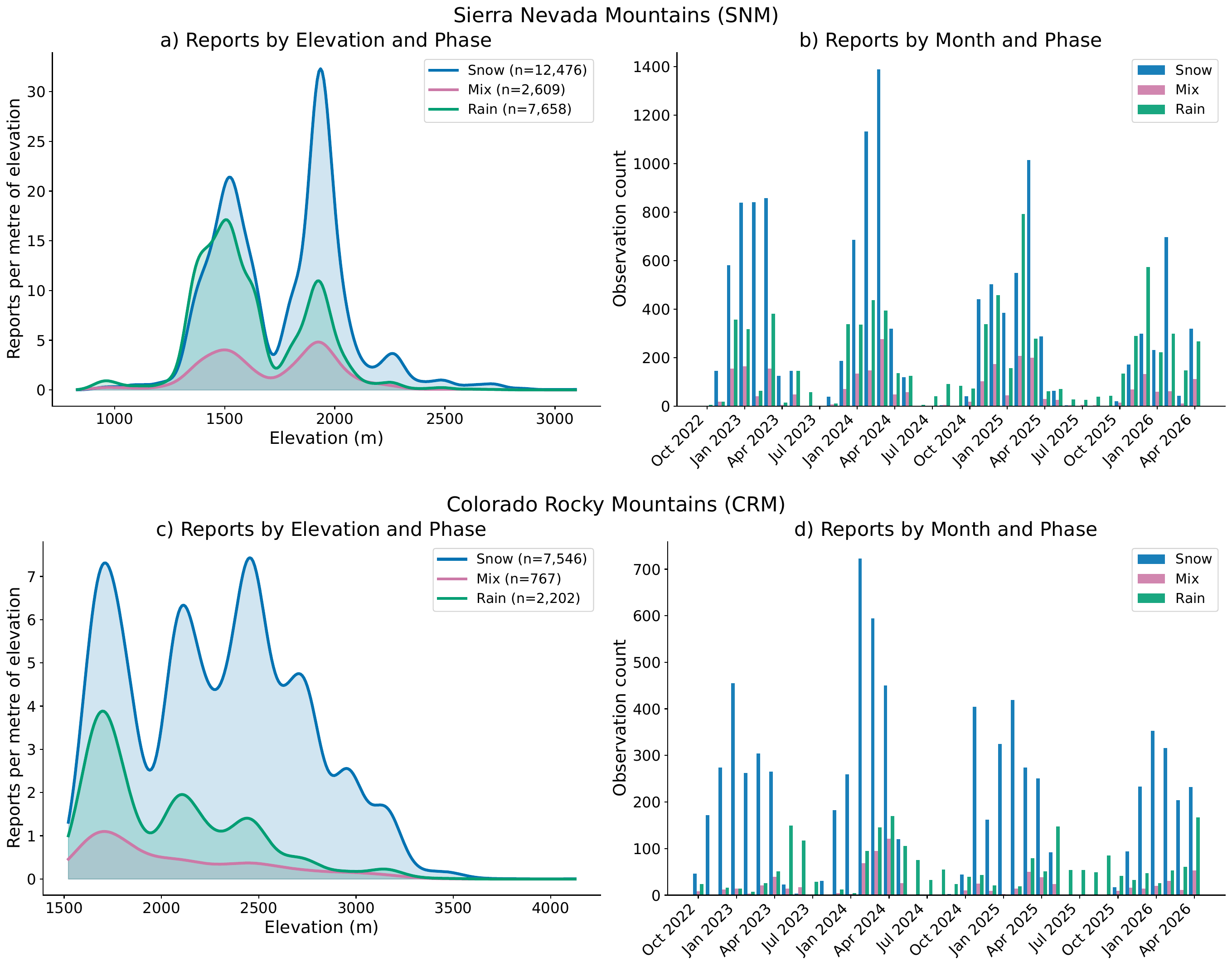}
  \caption{MRoS reports by elevation and by month, for SNM (a, b) and CRM (c, d). (a, c) Kernel density of report elevation for each phase. Phase totals are shown in the legend. (b, d) Monthly report counts by phase, October 2022 to May 2026.}
  \label{fig:report-dist}
\end{figure}

\begin{figure}[!htbp]
  \centering
  \includegraphics[width=0.85\textwidth]{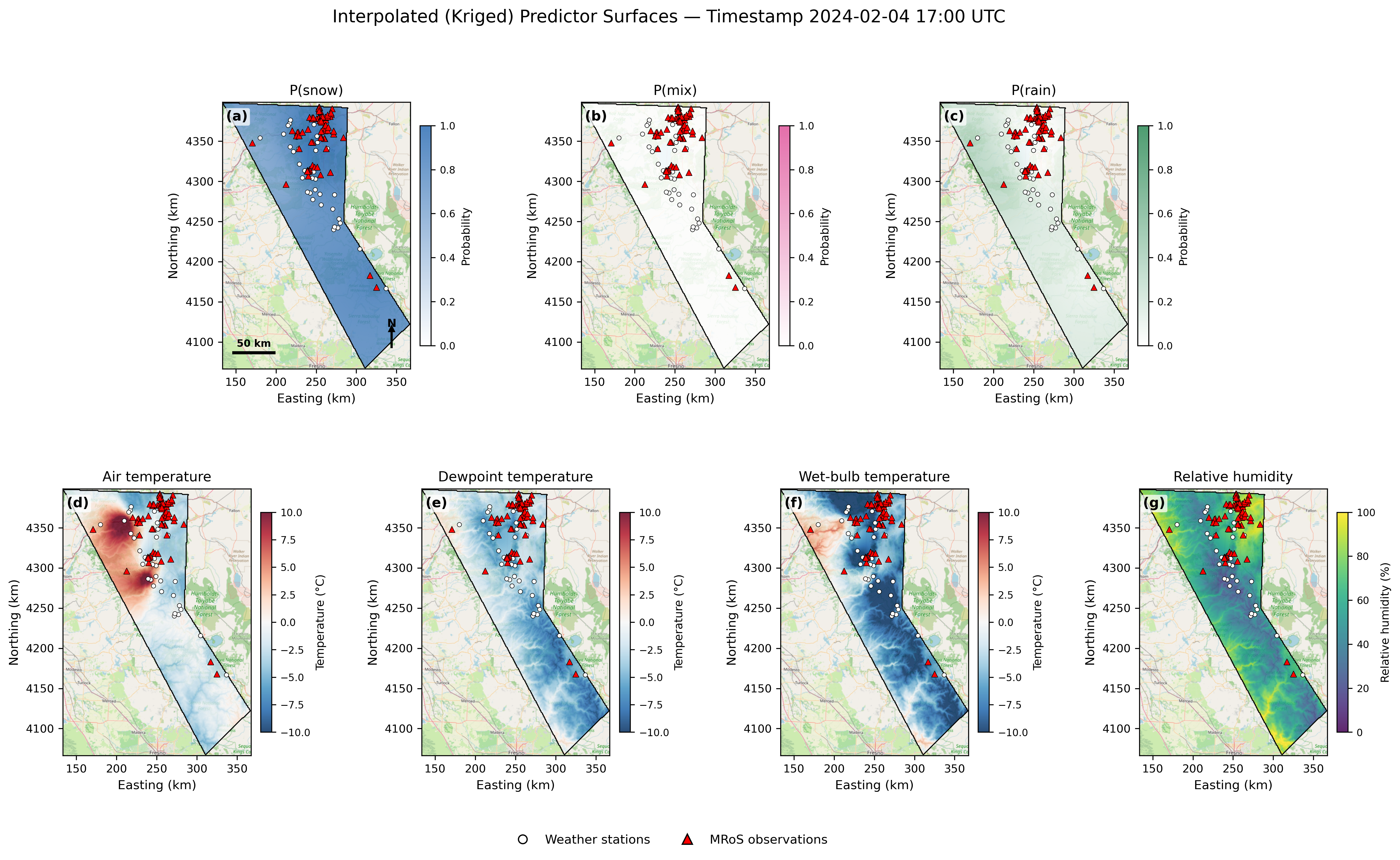}\\[2pt]
  \includegraphics[width=0.85\textwidth]{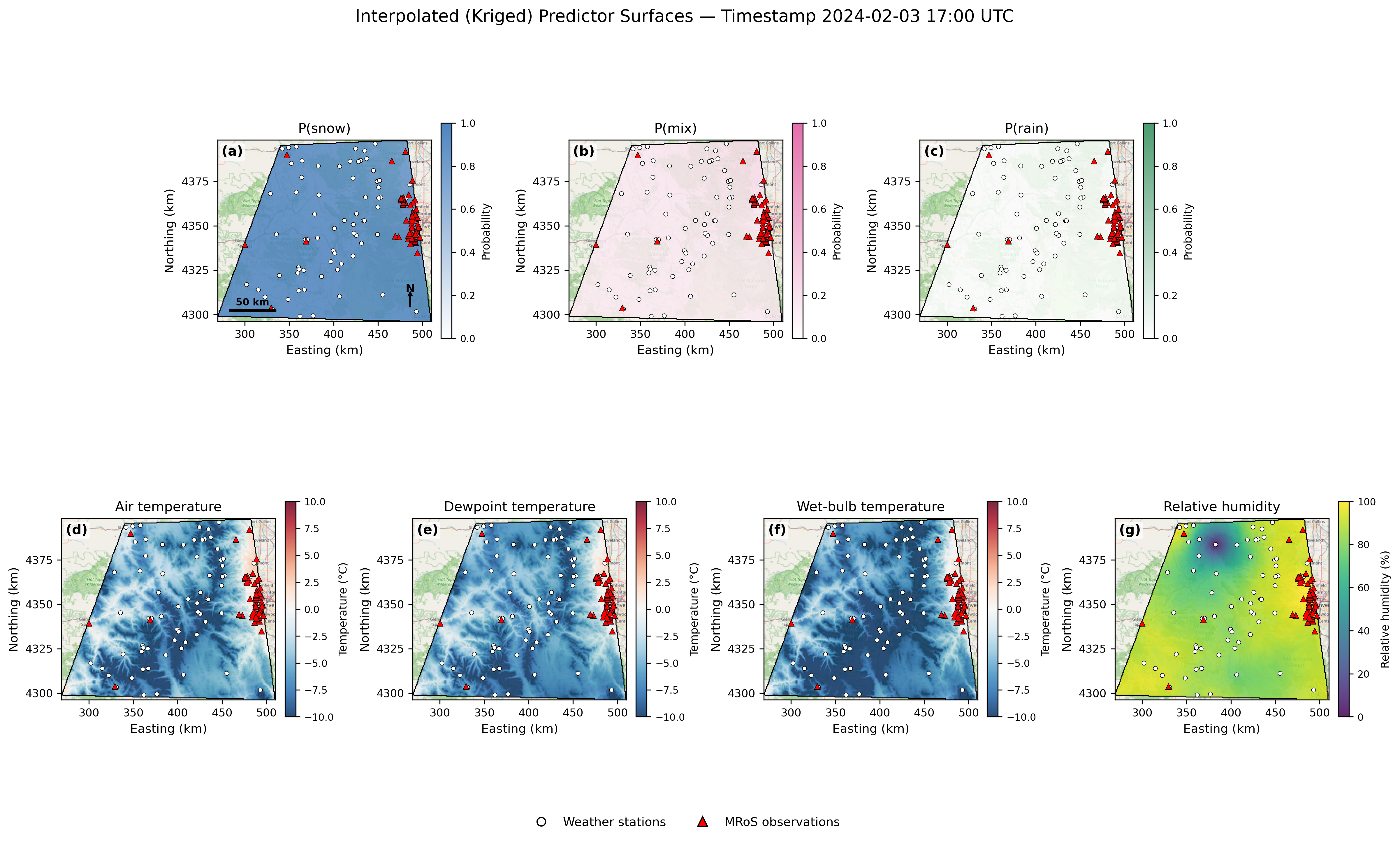}
  \caption{Kriged predictor surfaces on the 1-km analysis grid for (top) Sierra Nevada Mountains at 2024-02-04 17:00 UTC and (bottom) Colorado Rocky Mountains at 2024-02-03 17:00 UTC, two independent storm timestamps. Within each block, panels (a)--(c) are the kriged MRoS phase probabilities and panels (d)--(g) are kriged air, dewpoint, and wet-bulb temperature, and relative humidity. Open circles mark contributing stations and red triangles are MRoS reports at that timestamp.}
  \label{fig:interpolations}
\end{figure}

\begin{figure}[!htbp]
  \centering
  \includegraphics[width=0.80\textwidth]{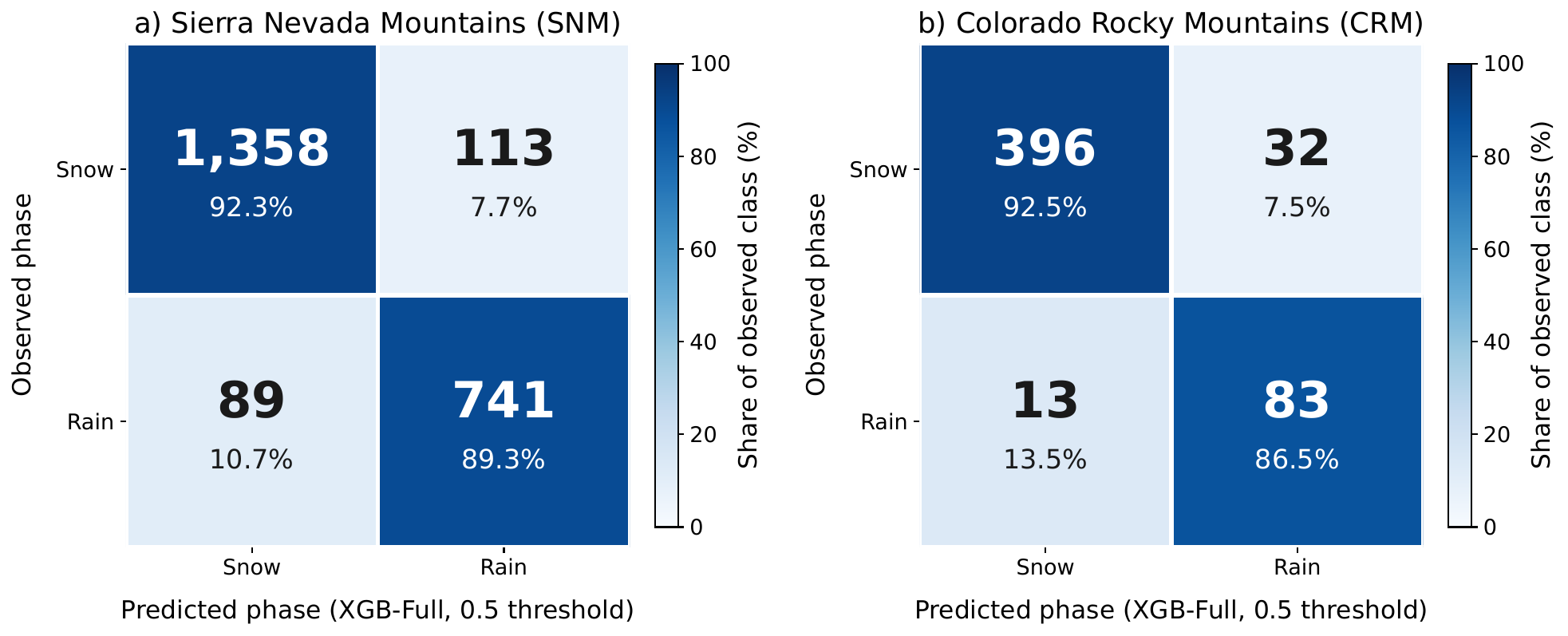}
  \caption{Test-split confusion matrices for XGB-Full under the binary rule (no envelope), with mixed reports excluded: (a) SNM, $n$ = 2,301; (b) CRM, $n$ = 524. Each cell shows the count and, beneath it, that count as a percentage of the observed class. Cell color encodes that percentage, so the diagonal cells are snow and rain recall.}
  \label{fig:confusion}
\end{figure}

\begin{figure}[!htbp]
  \centering
  \includegraphics[width=0.98\textwidth]{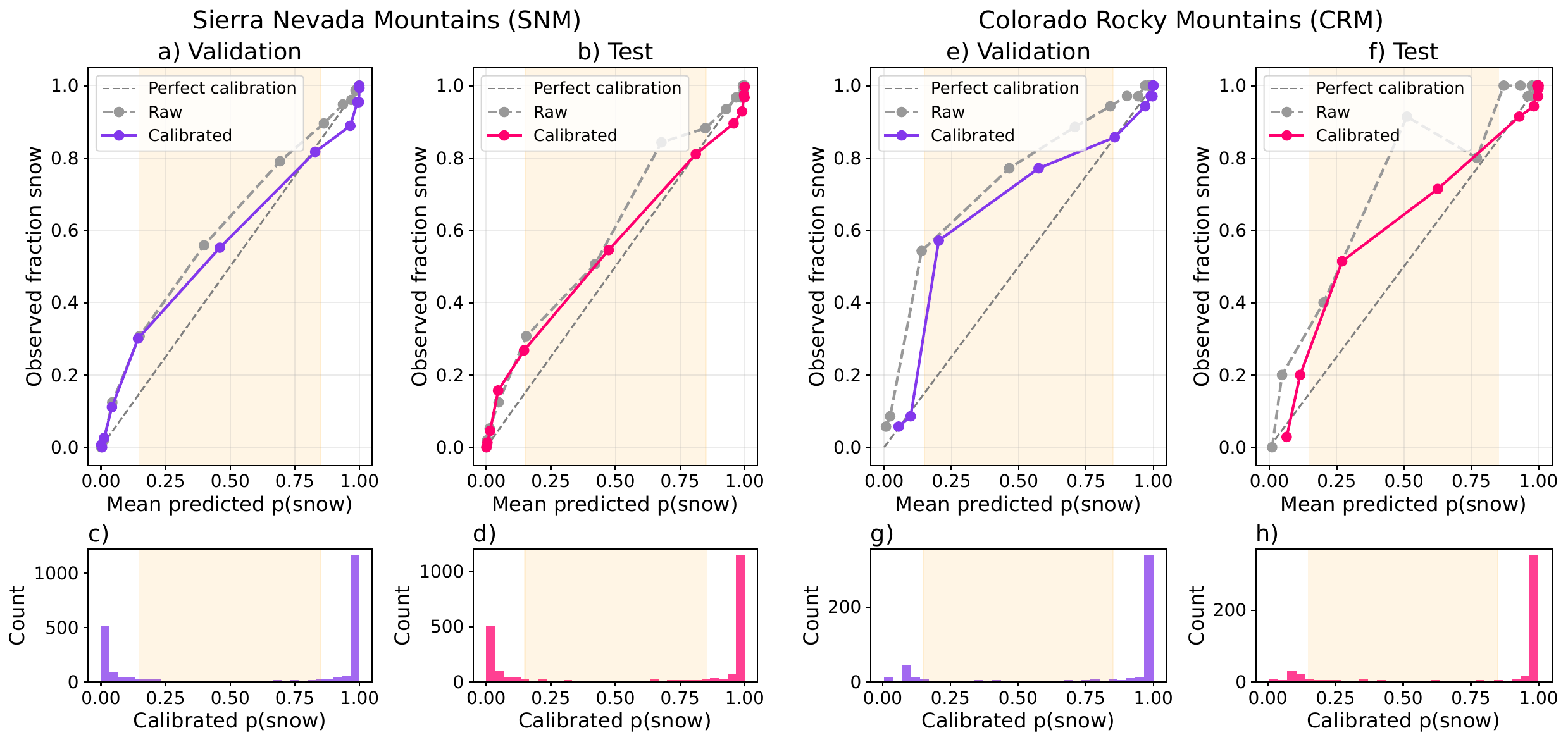}
  \caption{Reliability diagrams (a, b, e, f) and calibrated $p(\mathrm{snow})$ histograms (c, d, g, h), for validation (a, c, e, g) and test (b, d, f, h). Panels (a--d) are SNM and (e--h) are CRM. Gray dashed lines are raw XGBoost scores and colored lines are beta-calibrated probabilities, both in 15 quantile bins. The diagonal marks perfect calibration. Shading marks the envelope at $T_w = \degC{0}$ ($p(\mathrm{snow})$ between 0.15 and 0.85).}
  \label{fig:calibration}
\end{figure}

\begin{figure}[!htbp]
  \centering
  \includegraphics[width=0.85\textwidth]{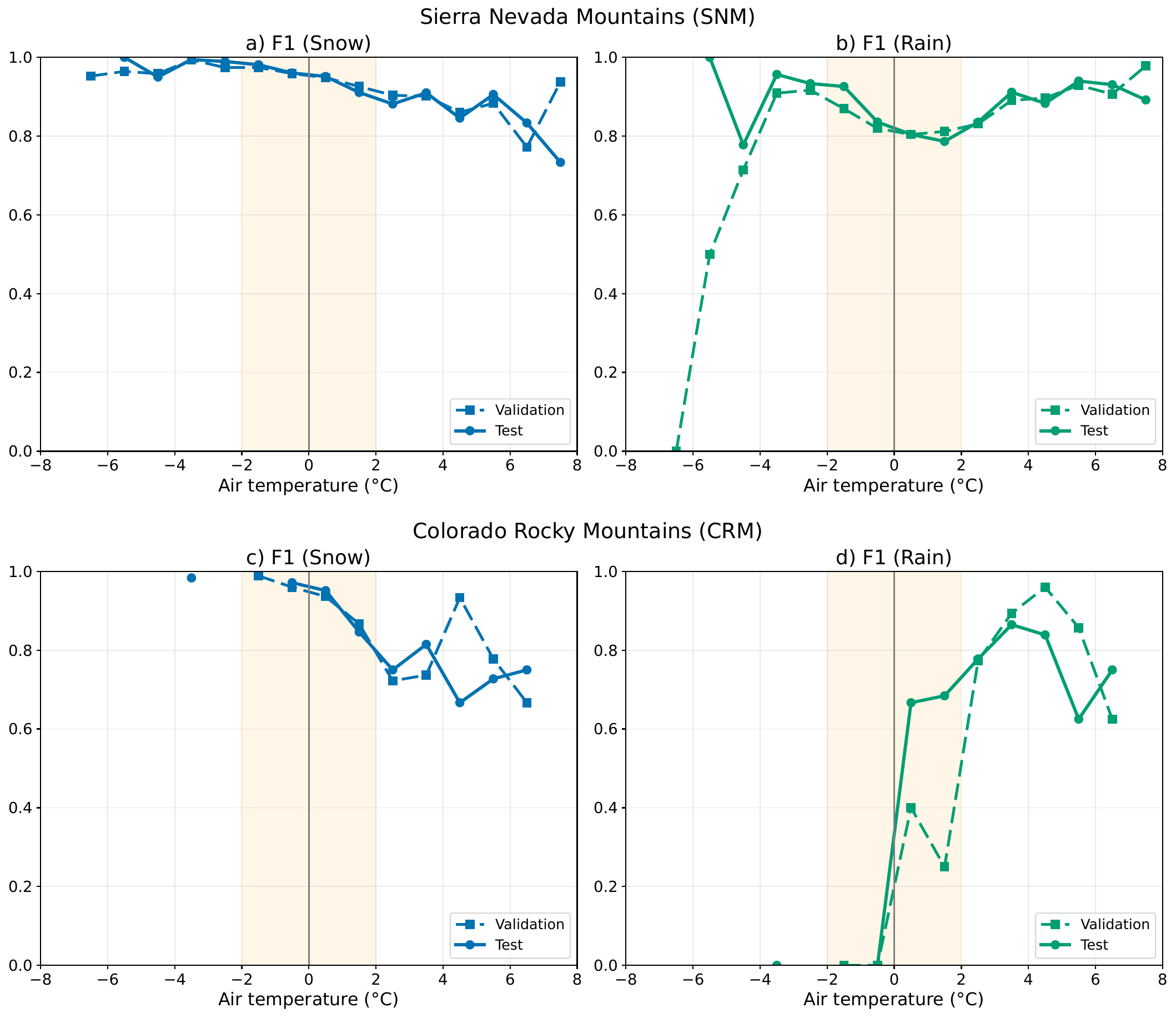}
  \caption{As in Fig.~\ref{fig:twet}, but in \degC{1} air-temperature bins: snow $F_1$ (a, c) and rain $F_1$ (b, d) for SNM (a, b) and CRM (c, d), under the binary rule. Orange shading marks near-freezing $\pm$\degC{2}.}
  \label{fig:f1-tair}
\end{figure}

\begin{figure}[!htbp]
  \centering
  \includegraphics[width=0.98\textwidth]{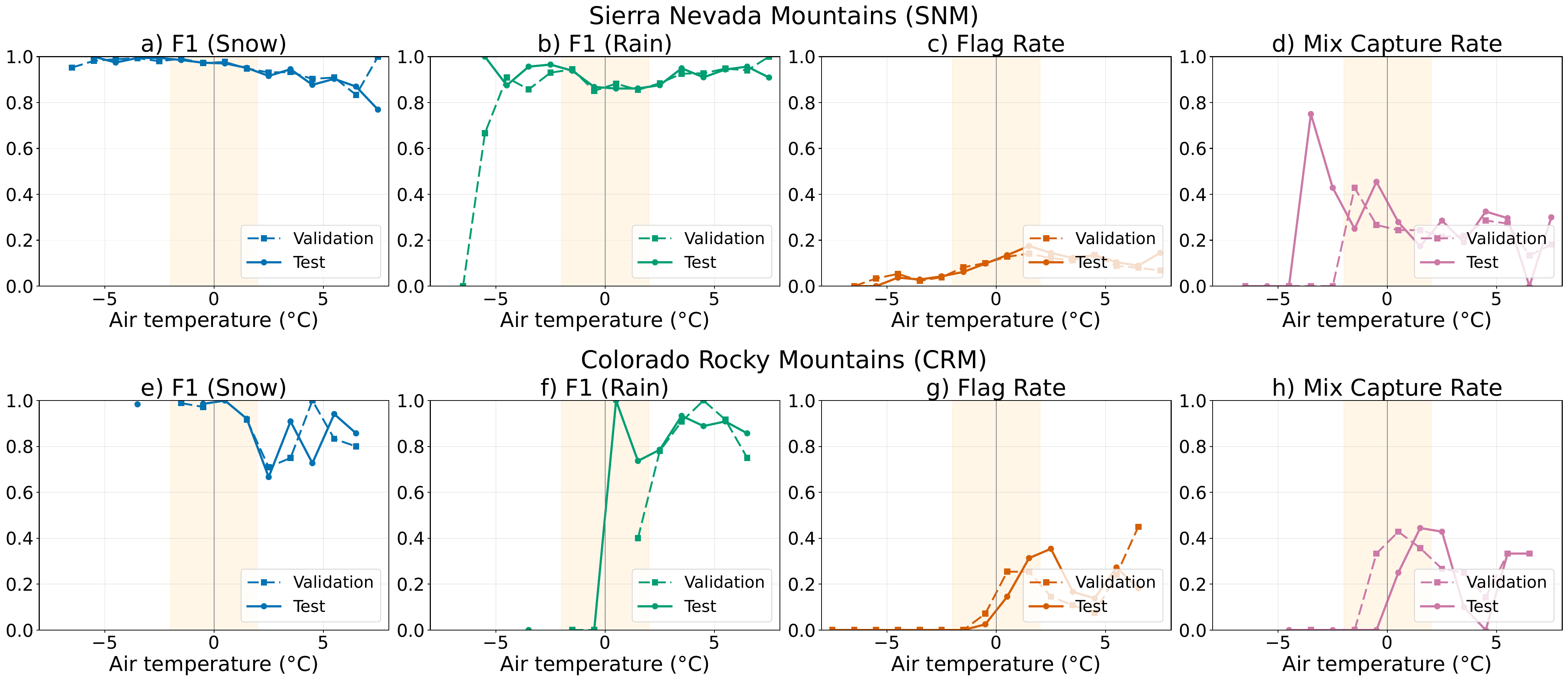}
  \caption{As in Fig.~\ref{fig:selective-twet}, but in \degC{1} air-temperature bins, for SNM (a--d) and CRM (e--h). Orange shading marks near freezing $\pm$\degC{2}.}
  \label{fig:selective-tair}
\end{figure}

\begin{figure}[!htbp]
  \centering
  \includegraphics[width=0.95\textwidth]{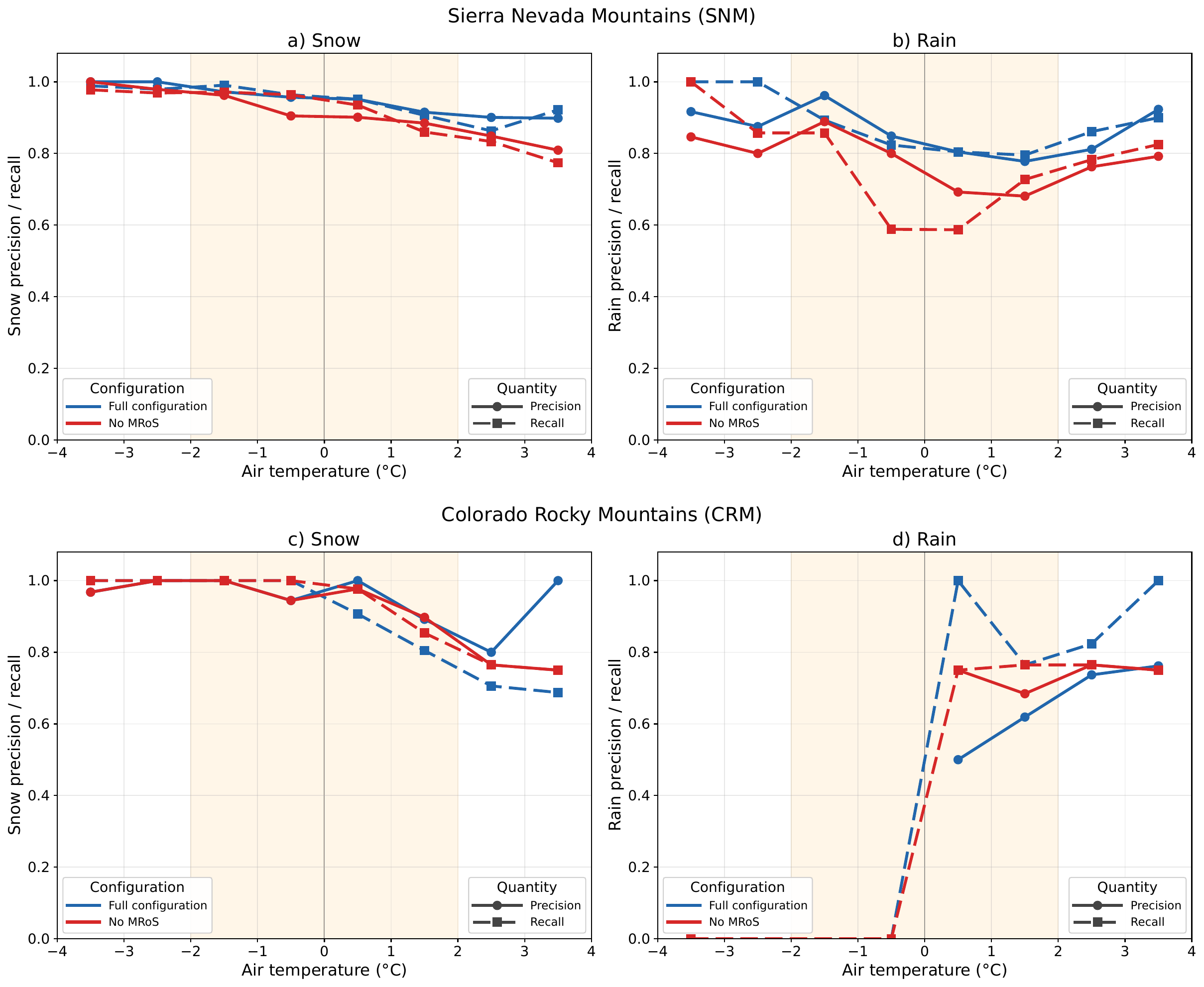}
  \caption{As in Fig.~\ref{fig:mros-contrib}, but in \degC{1} air-temperature bins from $-$4 to \degC{4}: snow (a, c) and rain (b, d) for SNM (a, b) and CRM (c, d). Missing points in CRM rain reflect bins with too few rain observations.}
  \label{fig:mros-contrib-tair}
\end{figure}

\begin{figure}[!htbp]
  \centering
  \includegraphics[width=0.95\textwidth]{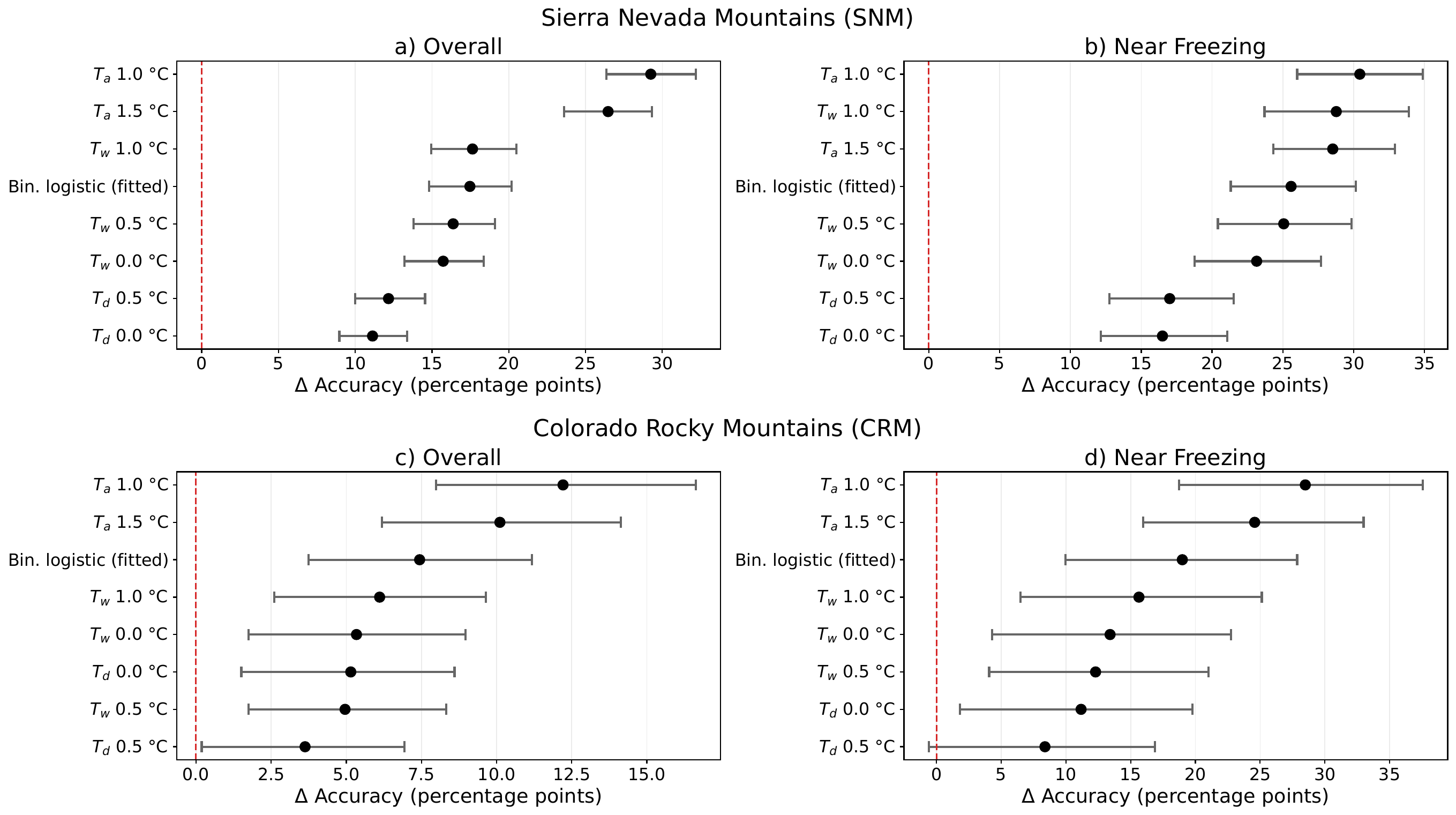}
  \caption{XGB-Full accuracy minus benchmark accuracy (percentage points), with 95\% confidence intervals, under the binary rule. Panels (a, c) are overall and (b, d) are near-freezing; (a, b) are SNM and (c, d) are CRM. Benchmarks are ordered by the size of the difference within each panel. The red dashed line marks no difference.}
  \label{fig:forest}
\end{figure}

\begin{figure}[!htbp]
  \centering
  \includegraphics[width=0.95\textwidth]{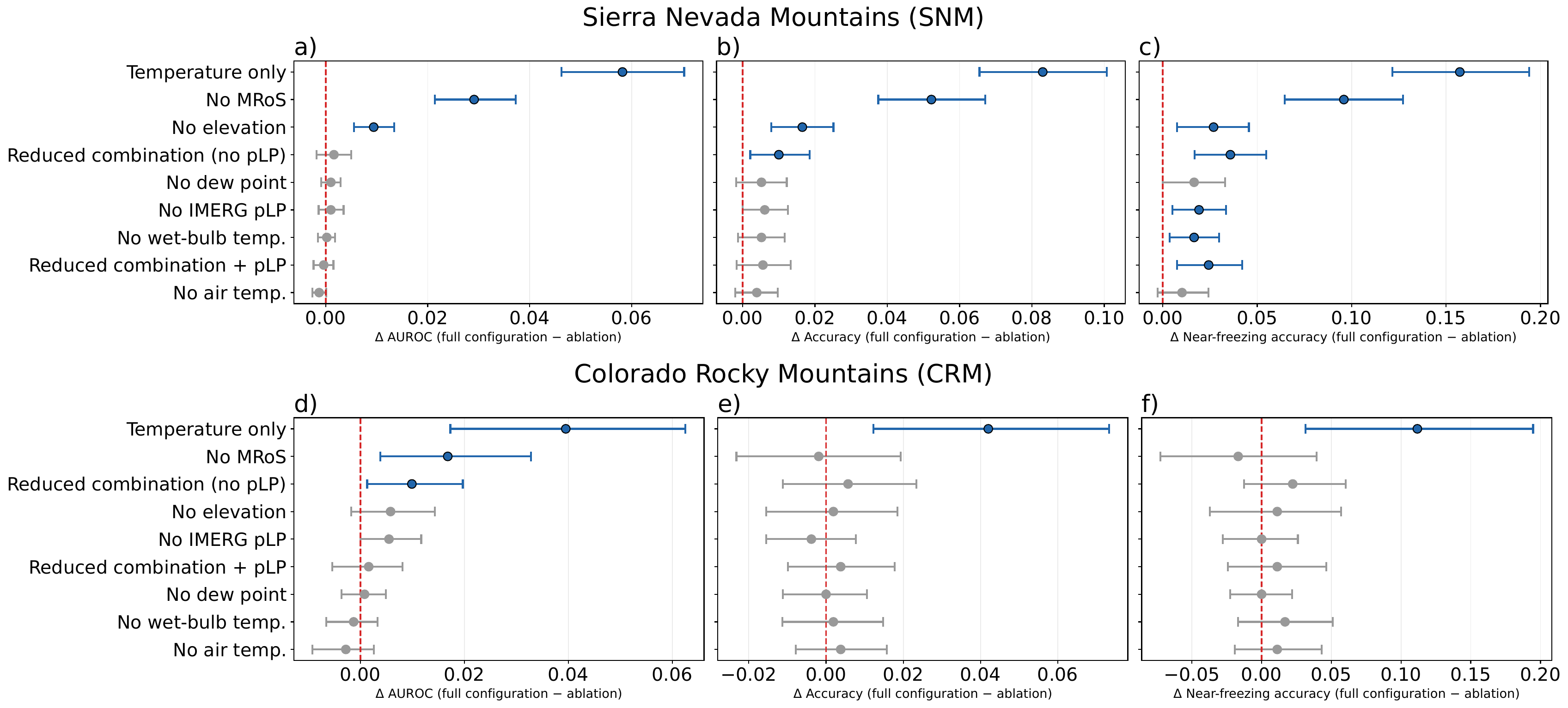}
  \caption{XGB-Full minus each ablation configuration, with 95\% confidence intervals, for AUROC (a, d), overall accuracy (b, e) and near-freezing accuracy (c, f). Panels (a--c) are SNM and (d--f) are CRM. Positive values mean the removed predictors were contributing. Blue markers with dark edges have intervals that exclude zero, suggesting significance; gray markers show intervals that cross it. Configurations are ordered by their AUROC difference.}
  \label{fig:ablation-ci}
\end{figure}

Additional figures and tables provide further context and support visualization of input data (Fig.~\ref{fig:report-dist}), interpolated predictors (Fig.~\ref{fig:interpolations}), model hyperparameter setup (Table~\ref{tab:config}) and complementary results to the main findings (Figs.~\ref{fig:confusion}--\ref{fig:ablation-ci}, Tables~\ref{tab:benchmark}--\ref{tab:ablation}).

\clearpage

\begin{table}[!htbp]
  \centering
  \caption{XGB-Full hyperparameters. The upper block has fixed parameters, while the class weight (XGBoost \texttt{scale\_pos\_weight}) was tuned separately for each domain on the validation split, to minimize the gap between snow recall and rain recall.}
  \label{tab:config}
  \footnotesize
  \setlength{\tabcolsep}{6pt}
  \renewcommand{\arraystretch}{1.2}
  \begin{tabular}{L{5.0cm}L{3.0cm}L{7.0cm}}
    \toprule
    Parameter & Value & Role \\
    \midrule
    \multicolumn{3}{l}{\vrule height 10pt width0pt\relax\emph{Fixed}} \\[2pt]
    Objective & Binary, logistic & Log-loss optimization; output in $(0,1)$ \\
    Tree method & Histogram & Histogram-based split finding \\
    Maximum depth & 6 & Maximum interaction order per tree \\
    Learning rate & 0.05 & Shrinkage applied to each tree's contribution \\
    Minimum child weight & 5 & Minimum summed instance weight per leaf \\
    L2 regularization & 1.0 & Penalty on leaf weights \\
    Maximum boosting rounds & 2000 & Upper bound before early stopping \\
    Early-stopping patience rounds & 50 &
    Rounds without validation improvement before halting \\[8pt]
    \multicolumn{3}{l}{\emph{Tuned on validation} (SNM / CRM)} \\[2pt]
    Class weight & 0.40 / 0.15 &
    Searched over 14 values in $[0.05, 2.0]$; minimizes
    $|$snow recall $-$ rain recall$|$ \\
    \bottomrule
  \end{tabular}
\end{table}

\begin{table}[!htbp]
  \centering
  \caption{Test-split performance of XGB-Full under the binary rule and the eight benchmark partitioning methods, with 95\% confidence intervals. Methods are ordered by overall accuracy within each domain, and bold marks the best method in each column. NF = near-freezing subset (\degC{-2} $\le$ $T_w$ $\le$ \degC{2}; $n$ = 782 in SNM, $n$ = 179 in CRM).}
  \label{tab:benchmark}
  \scriptsize
  \setlength{\tabcolsep}{5pt}
  \begin{tabular}{llcccc}
    \toprule
    Domain & Method & Accuracy (\%) & Macro $F_1$ & NF accuracy (\%) &
    NF macro $F_1$ \\
    \midrule
    SNM & \textbf{XGB-Full} & \textbf{91.2 (89.9--92.5)} & \textbf{0.905 (0.891--0.920)} & \textbf{85.6 (82.9--88.3)} & \textbf{0.855 (0.828--0.882)} \\
    & $T_d = \degC{0.0}$ & 80.1 (77.9--82.2) & 0.781 (0.757--0.802) & 69.1 (65.2--72.8) & 0.689 (0.651--0.726) \\
    & $T_d = \degC{0.5}$ & 79.1 (76.8--81.2) & 0.756 (0.732--0.779) & 68.5 (64.6--72.3) & 0.676 (0.637--0.713) \\
    & $T_w = \degC{0.0}$ & 75.5 (73.0--77.9) & 0.698 (0.671--0.725) & 62.4 (58.7--66.2) & 0.618 (0.580--0.655) \\
    & $T_w = \degC{0.5}$ & 74.8 (72.3--77.3) & 0.675 (0.648--0.702) & 60.5 (56.6--64.4) & 0.577 (0.538--0.616) \\
    & Bin.\ logistic (refit) & 73.8 (71.1--76.4) & 0.700 (0.672--0.727) & 60.0 (56.1--63.9) & 0.598 (0.558--0.636) \\
    & $T_w = \degC{1.0}$ & 73.6 (70.9--76.2) & 0.645 (0.617--0.674) & 56.8 (52.7--61.0) & 0.510 (0.472--0.550) \\
    & $T_a = \degC{1.5}$ & 64.8 (62.0--67.5) & 0.645 (0.618--0.672) & 57.0 (53.0--61.1) & 0.514 (0.475--0.552) \\
    & $T_a = \degC{1.0}$ & 62.0 (59.2--64.8) & 0.620 (0.592--0.647) & 55.1 (51.0--59.4) & 0.469 (0.432--0.508) \\[6pt]
    CRM & \textbf{XGB-Full} & \textbf{91.4 (88.4--94.1)} & \textbf{0.867 (0.821--0.906)} & \textbf{82.7 (76.4--88.3)} & \textbf{0.820 (0.753--0.877)} \\
    & $T_d = \degC{0.5}$ & 87.8 (84.7--90.8) & 0.771 (0.717--0.818) & 74.3 (67.2--81.3) & 0.692 (0.614--0.761) \\
    & $T_w = \degC{0.5}$ & 86.5 (82.7--89.9) & 0.763 (0.706--0.816) & 70.4 (62.4--77.7) & 0.651 (0.563--0.732) \\
    & $T_d = \degC{0.0}$ & 86.3 (82.7--89.7) & 0.769 (0.719--0.816) & 71.5 (64.3--78.7) & 0.684 (0.610--0.755) \\
    & $T_w = \degC{0.0}$ & 86.1 (82.1--89.8) & 0.780 (0.726--0.832) & 69.3 (60.8--77.1) & 0.673 (0.586--0.754) \\
    & $T_w = \degC{1.0}$ & 85.3 (81.5--88.8) & 0.718 (0.658--0.774) & 67.0 (59.1--74.9) & 0.559 (0.473--0.646) \\
    & Bin.\ logistic (refit) & 84.0 (80.1--87.7) & 0.677 (0.618--0.737) & 63.7 (55.8--71.4) & 0.514 (0.439--0.593) \\
    & $T_a = \degC{1.5}$ & 81.3 (77.0--85.5) & 0.747 (0.695--0.796) & 58.1 (50.3--66.1) & 0.581 (0.500--0.660) \\
    & $T_a = \degC{1.0}$ & 79.2 (74.6--83.6) & 0.739 (0.687--0.788) & 54.2 (45.9--62.4) & 0.537 (0.453--0.618) \\
    \bottomrule
  \end{tabular}
\end{table}

\begin{sidewaystable}[p]
  \centering
  \caption{Test-split performance of each ablation configuration under the binary rule, with 95\% confidence intervals. Predictor abbreviations are included, where $T_a$, $T_d$, and $T_w$ are for air, dewpoint, and wet-bulb temperature, respectively, and $E$ is for elevation, $P$ for the IMERG probability of liquid precipitation, and $M$ for the three MRoS phase surfaces. $n$ is the resulting predictor count. NF denotes the near-freezing subset (\degC{-2} $\le$ $T_w$ $\le$ \degC{2}).}
  \label{tab:ablation}
  \scriptsize
  \setlength{\tabcolsep}{5pt}
  \begin{tabular}{llcccccc}
    \toprule
    Domain & Configuration & Predictors retained & $n$ & Macro $F_1$ &
    AUROC & NF accuracy (\%) & NF AUROC \\
    \midrule
    SNM & Full configuration (XGB-Full) & $T_a$, $T_d$, $T_w$, $E$, $P$, $M$ & 8 & 0.905 (0.891--0.919) & 0.965 (0.957--0.973) & 85.6 (82.9--88.3) & 0.922 (0.902--0.941) \\
    & No MRoS surfaces & $T_a$, $T_d$, $T_w$, $E$, $P$ & 5 & 0.850 (0.832--0.867) & 0.936 (0.925--0.947) & 76.0 (72.8--79.1) & 0.861 (0.835--0.888) \\
    & No IMERG pLP & $T_a$, $T_d$, $T_w$, $E$, $M$ & 7 & 0.899 (0.885--0.913) & 0.964 (0.956--0.972) & 83.6 (80.8--86.3) & 0.916 (0.895--0.936) \\
    & No elevation & $T_a$, $T_d$, $T_w$, $P$, $M$ & 7 & 0.887 (0.873--0.902) & 0.956 (0.947--0.964) & 82.9 (80.1--85.7) & 0.905 (0.882--0.926) \\
    & Temperature only & $T_a$, $T_d$, $T_w$ & 3 & 0.817 (0.797--0.836) & 0.907 (0.892--0.921) & 69.8 (66.3--73.3) & 0.796 (0.761--0.830) \\
    & Reduced combination & $T_w$, $E$, $P$, $M$ & 6 & 0.900 (0.885--0.914) & 0.966 (0.958--0.973) & 83.1 (80.2--85.9) & 0.922 (0.902--0.941) \\
    & Reduced combination, no pLP & $T_w$, $E$, $M$ & 5 & 0.895 (0.880--0.909) & 0.963 (0.955--0.971) & 82.0 (79.0--84.8) & 0.917 (0.895--0.937) \\[6pt]
    CRM & Full configuration (XGB-Full) & $T_a$, $T_d$, $T_w$, $E$, $P$, $M$ & 8 & 0.867 (0.820--0.906) & 0.965 (0.941--0.982) & 82.7 (76.4--88.3) & 0.920 (0.864--0.962) \\
    & No MRoS surfaces & $T_a$, $T_d$, $T_w$, $E$, $P$ & 5 & 0.863 (0.820--0.903) & 0.948 (0.916--0.973) & 84.4 (78.5--89.7) & 0.896 (0.836--0.946) \\
    & No IMERG pLP & $T_a$, $T_d$, $T_w$, $E$, $M$ & 7 & 0.871 (0.825--0.910) & 0.959 (0.935--0.978) & 82.7 (76.5--88.3) & 0.903 (0.841--0.951) \\
    & No elevation & $T_a$, $T_d$, $T_w$, $P$, $M$ & 7 & 0.862 (0.818--0.901) & 0.959 (0.936--0.977) & 81.6 (75.7--87.0) & 0.912 (0.857--0.956) \\
    & Temperature only & $T_a$, $T_d$, $T_w$ & 3 & 0.798 (0.746--0.846) & 0.925 (0.897--0.951) & 71.5 (63.8--78.6) & 0.791 (0.715--0.862) \\
    & Reduced combination & $T_w$, $E$, $P$, $M$ & 6 & 0.862 (0.816--0.903) & 0.963 (0.940--0.981) & 81.6 (75.6--87.4) & 0.924 (0.873--0.965) \\
    & Reduced combination, no pLP & $T_w$, $E$, $M$ & 5 & 0.853 (0.803--0.896) & 0.955 (0.930--0.974) & 80.4 (73.7--86.6) & 0.901 (0.842--0.948) \\
    \bottomrule
  \end{tabular}
\end{sidewaystable}

\clearpage

%%%%%%%%%%%%%%%%%%%%%%%%%%%%%%%%%%%%%%%%%%%%%%%%%%%%%%%%%%%%%%%%%%%%%
% REFERENCES
%%%%%%%%%%%%%%%%%%%%%%%%%%%%%%%%%%%%%%%%%%%%%%%%%%%%%%%%%%%%%%%%%%%%%
\bibliographystyle{ametsocV6}
\bibliography{references}

\end{document}